\documentclass[journal]{IEEEtran}
\usepackage{graphicx}
\usepackage{amsmath}
\usepackage[noend]{algpseudocode}
\usepackage{algorithmicx,algorithm}
\usepackage{amsthm}
\usepackage{amsfonts}
\usepackage{subfigure} 
\usepackage{color}
\usepackage{cite}
\usepackage{setspace}

\newtheorem{Theorem}{Theorem}

\newtheorem{Corollary}{Corollary}
\newtheorem{Proposition}{Proposition}

\usepackage{amssymb}
\usepackage{color}
\usepackage{amssymb}
\usepackage{booktabs}
\usepackage{makecell}
\usepackage{threeparttable}
\usepackage[table]{xcolor}
\graphicspath{{images/}}
\usepackage{booktabs}
\usepackage{multirow} 
\usepackage{makecell}
\usepackage{stfloats,enumitem,comment,placeins}
 \usepackage[numbers,sort&compress]{natbib}
 \newtheorem{remark}{Remark}
\usepackage{stfloats}
\usepackage{amsmath}
\usepackage{amssymb}
\usepackage{enumitem}
\usepackage{threeparttable}
\usepackage{comment}
\usepackage{bm}
\usepackage{amssymb}        
\usepackage{booktabs}       
\usepackage{makecell}       
\usepackage[table]{xcolor}  
\usepackage{tabularx}
\begin{document}	
\title{Fluid-Spatiotemporal Stochastic Geometry for Nonstationary Wireless Networks:\\ Field--Measure Coupling and Coverage Evolution}
	
\author{Wen-Yu Dong,  Yuchao Hou, Zheng Lin, Yu Yao, Weiwei Jiang,  \\ Qi Bi,~\IEEEmembership{Fellow,~IEEE}, Sheng Chen,~\IEEEmembership{Life Fellow,~IEEE}	%
	
	\thanks{W.-Y. Dong and Q. Bi are with Future Technology Research Center, China Telecom Research Institute, Beijing 102209, China (emails: dongwy; qibi@chinatelecom.cn).} %
	\thanks{Y. Hou is with the Shanxi Key Laboratory of Cryptography and Data Locality, School of Computer Science and Artificial Intelligence, Shanxi Normal University, Taiyuan 030031, China (e-mail: yuchaohou@sxnu.edu.cn).}
	\thanks{Z. Lin is with the Interdisciplinary Centre for Security, Reliability and Trust (SnT), University of Luxembourg, L-1855 Luxembourg, Luxembourg (email: zhenglin@ieee.org).}
	\thanks{Y. Yao is with the School of Information and Communication Engineering, Hainan University, Haikou, 266000, China (email: yaoyu@hainanu.edu.cn).}
	\thanks{W. Jiang is with the School of Information and Communication Engineering, Beijing University of Posts and Telecommunications, Beijing, 100876, China (E-mail: jww@bupt.edu.cn).}
	\thanks{S. Chen is with School of Electronics and Computer Science, University of Southampton, Southampton SO17 1BJ, U.K. (email: sqc@ecs.soton.ac.uk).} %
 
\vspace*{-5mm}
}

\maketitle 

\begin{abstract}
	The spatial evolution of mobile users changes both where wireless coverage is evaluated and how base stations (BSs) are activated. Characterizing the resulting network-wide performance requires accounting for the coupling between a continuum demand field and the conditional spatial distribution of active BSs. This paper develops a coverage-response analysis within fluid-spatiotemporal stochastic geometry, where a population-balanced user-intensity field governs the independent thinning of a multi-tier Poisson network. Under biased average-power association and Rayleigh fading, we derive spatially resolved association probabilities and signal-to-interference-plus-noise ratio coverage. An exact evolution identity then relates demand-weighted coverage to user transport, population sources, and changes in conditional BS activity, with a corresponding finite-region boundary correction. The resulting nonlocal response kernel captures the competing effects of candidate serving, association exclusion, and interference. It further provides a marginal coverage criterion and a finite-change bound for reallocating expected BS activation intensity under a fixed budget. We also characterize the nonadditive interaction between demand redistribution and infrastructure reconfiguration through an exact finite-difference identity and a kernel-based representation. Numerical experiments with controlled demand fields and demand fields reconstructed from real mobility traces illustrate the resulting coverage responses and spatial interactions.
\end{abstract}

\begin{IEEEkeywords}
	Fluid-spatiotemporal stochastic geometry, nonstationary wireless networks, demand-aware BS activation, coverage dynamics, spatial sensitivity, field--measure coupling.
\end{IEEEkeywords}

\section{Introduction}\label{sec:intro} 

\IEEEPARstart{S}{tochastic} geometry (SG) provides a mathematical foundation for characterizing networks through the spatial statistics of discrete entities and their interactions \cite{Baccelli2009,Haenggi2012}. Its application to wireless networks has established analytical descriptions of association, interference, and coverage under a broad range of spatial models. In nonstationary systems, however, network behavior is also shaped by the evolution of macroscopic spatial fields, including the distribution and transport of information demand. The relationship between these continuous fields and the random measures representing network entities is therefore an important aspect of dynamic network modeling.

A continuum field describes the spatial distribution and evolution of aggregate demand, whereas a random measure describes the locations and statistical variability of discrete network entities. Previous fluid-spatiotemporal SG (F-STSG) work established the population-balance and transport representation of evolving fields \cite{Dong2026FSTSG,Dong2026FSTSGIoTJ}. These kinematic relations alone do not determine wireless performance: a connection is also needed between the demand field and the conditional distribution of active infrastructure. We establish this connection through a demand-conditioned random network measure and analyze the resulting association, interference, and coverage.

The central problem is to determine how an evolving demand field changes wireless coverage when it affects both the spatial distribution of users and the conditional activity of base stations (BSs). User redistribution changes the weighting of local coverage, while changes in BS activity alter serving opportunities, association, and interference. These effects must be accounted for jointly to characterize the coverage response along a demand trajectory.

We address this problem by coupling population-balance dynamics to a demand-conditioned multi-tier Poisson network. We derive spatial association and signal-to-interference-plus-noise ratio (SINR) coverage expressions, establish their temporal response, and obtain a nonlocal kernel describing the sensitivity to active-BS intensity. The same kernel provides the basis for budget-preserving spatial activation analysis and a finite-change representation of demand--infrastructure interaction.

\subsection{Related Works}\label{sec:related_works} 

Foundational Poisson-network studies \cite{Andrews2011,Dhillon2012} established downlink coverage and multi-tier association analysis, while stochastic interference models \cite{Win2009} provided broader analytical foundations. These tools have been applied to heterogeneous terrestrial and non-terrestrial networks \cite{DongJSAC,DongTCOM,DongTCOM2,DongIoTJ}, and SG has also been used to analyze spatially structured aircraft interference \cite{10058140}. Beyond homogeneous Poisson point processes (PPPs), inhomogeneous point processes and user-centric deployment models captured spatially dependent association and coverage \cite{DiRenzo2018,Saha2017}, while real-world cellular studies compared coverage and electromagnetic exposure under homogeneous and inhomogeneous network representations \cite{Gontier2024}. These studies have provided the spatial-performance foundations for our analysis, and we focus on coverage response along a prescribed evolving continuum demand field.

\begin{table*}[t]
	\centering
	\small
	\renewcommand{\arraystretch}{1.1}
	\setlength{\tabcolsep}{3pt}
	\caption{Selected modeling emphases of representative approaches to nonstationary wireless performance analysis.}
	\label{tab:gap_analysis} 
	\vspace*{-2mm}
	\begin{threeparttable}
		\begin{tabular}{lccccc}
			\toprule
		\textbf{Analytical dimension} & Spatial SG & Load-aware SG & Spatiotemporal SG & Continuum field models & This work \\
			\midrule
			Discrete random BS geometry & \checkmark & \checkmark & \checkmark & $\triangle$ & \checkmark \\
			Demand-dependent BS activity & $\triangle$ & \checkmark & \checkmark & $\triangle$ & \checkmark \\
			Continuum demand balance and transport & -- & -- & $\triangle$ & \checkmark & \checkmark \\
			Association and SINR coverage & \checkmark & \checkmark & \checkmark & $\triangle$ & \checkmark \\
			Coverage response along demand evolution & $\triangle$ & $\triangle$ & $\triangle$ & $\triangle$ & \checkmark \\
			Budget-preserving spatial activation sensitivity & $\triangle$ & $\triangle$ & $\triangle$ & $\triangle$ & \checkmark \\
			Finite demand--infrastructure interaction & $\triangle$ & $\triangle$ & $\triangle$ & $\triangle$ & \checkmark \\
			\midrule
			\textbf{Representative studies} & \cite{DiRenzo2018,Saha2017} & \cite{Shojaeifard2017Dense,Cao2013BSEnergy} & \cite{Nigam2015,Yang2019} & \cite{Dong2026FSTSGIoTJ,Dong2026TMC} & This work \\
			\bottomrule
		\end{tabular}
		\begin{tablenotes}[flushleft]
			\scriptsize
			\item SG: stochastic geometry; SINR: signal-to-interference-plus-noise ratio; \checkmark: explicitly addressed; $\triangle$: partial or model-dependent; --: not a principal focus.
		\end{tablenotes}
	\end{threeparttable}
	\vspace*{-4mm}
\end{table*}

Load-aware infrastructure models addressed both BS activity and deployment density. Prior studies have examined on-demand BS activation in dense cellular networks \cite{Shojaeifard2017Dense}, energy-efficient tier-density selection \cite{Cao2013BSEnergy}, and load-dependent sleep control under nonuniform user distributions \cite{Willame2024}. Related work has addressed on-demand unmanned aerial vehicle deployment~\cite{Wang2023}, topology optimization for heterogeneous Internet of Things networks~\cite{zhang2026multiobjective}, and integrated sensing and communication in satellite--aerial--ground and low-altitude networks~\cite{paper4,CooperativeISAC2026,ISACWaveform2026}. In the downlink considered here, activating a BS creates a potential serving link for some users but can increase interference for others. We derive a criterion for when shifting activation from one region to another improves demand-weighted SINR coverage while keeping the expected number of active BSs fixed.

Temporal dependence in wireless networks has been studied from several perspectives. The survey \cite{Lu2021} reviewed spatiotemporal SG analysis, while the works \cite{Nigam2015,Krishnan2017} examined spatiotemporal cooperation, interference correlation, and joint coverage. Related studies have examined mobility-dependent outage correlation in finite regions and data recovery during low Earth orbit satellite handovers~\cite{Koufos2018,Lu2026LEOCoding}. The study \cite{Yang2019} related queue-dependent transmission activity to SINR coverage. In our present model, temporal variation is introduced through a prescribed evolving demand field, which determines the conditional BS distribution at each time. This permits analysis of the coverage response without specifying a joint stochastic process for BS activation histories.

A complementary modeling direction represented network dynamics through evolving continuum fields. Classical descriptions included kinematic-wave traffic models and variational transport formulations \cite{Lighthill1955,Benamou2000}. F-STSG uses a population balance to describe the evolution of spatial fields and provides a canonical reconstruction of the associated flux~\cite{Dong2026FSTSG,Dong2026FSTSGIoTJ}. In computing power networks, a reaction--advection--diffusion model describes how task arrivals, directed transport, load balancing, and processing change the spatial distribution of workload~\cite{Dong2026CPN}. Related field models have been used for flux-aware infrastructure provisioning~\cite{Dong2026TMC}, vorticity-guided routing~\cite{Dong2026VDR}, and physics-guided digital-twin synchronization~\cite{Dong2026TDT}. 
Closer to wireless performance analysis, the work \cite{DongFSAT} related orbital transport to interference evolution and time-varying outage. Unlike analyses that evaluate coverage under a prescribed spatial network configuration, we examine how an evolving demand field simultaneously changes the spatial weighting of coverage and the conditional distribution of active BSs. The resulting field--measure coupling enables us to characterize the coverage response to demand evolution and to evaluate the marginal effect of spatial activation reallocation under a fixed expected BS budget.

\subsection{Main Contributions}\label{S1.2}

This paper extends F-STSG from continuum demand dynamics to wireless performance analysis. The main contributions are as follows.
\begin{itemize}
	\item \textbf{Field--measure coupling and conditional coverage:} We formulate a connection between a population-balanced demand field and the conditional random measure of active infrastructure. For multi-tier Poisson BSs with demand-dependent activation, this yields spatially inhomogeneous active intensities. We derive association and SINR coverage expressions under biased average-power association and Rayleigh fading.
	
	\item \textbf{Coverage evolution and nonlocal response:} We establish an exact evolution identity for demand-weighted coverage under population-balanced demand dynamics, including a boundary correction for finite regions. A nonlocal response kernel quantifies how spatial changes in active-BS intensity jointly affect serving opportunities, association exclusion, and interference. Combining this kernel with demand-dependent activation yields the first-order coverage response to demand perturbations and provides the basis for spatial activation sensitivity analysis.
	
	\item \textbf{Budget-preserving activation and finite interaction:} We use the response kernel to obtain the marginal coverage value of spatial BS activation. Under a fixed expected active-BS budget, we derive a finite-transfer improvement bound and necessary first-order stationarity conditions. We further express the nonadditive interaction between demand redistribution and infrastructure reconfiguration through an exact finite-change identity and a response-kernel path representation.
\end{itemize}

Table~\ref{tab:gap_analysis} compares the analytical scope of representative approaches. Our emphasis is the connection from continuum demand evolution to conditional wireless coverage and its spatial sensitivity. The resulting response kernel relates demand dynamics to network performance and provides a criterion for reallocating active-BS intensity under a fixed expected budget.
Section~\ref{sec:system_model} introduces the demand and conditional network models. Section~\ref{sec:network_metrics} derives the spatial coverage expressions and temporal response. Section~\ref{sec:spatial_implications} develops budget-constrained activation criteria and finite field--measure interaction results. Section~\ref{sec:numerical_evaluation} presents the numerical evaluation, and Section~\ref{sec:conclusion} concludes the paper.

The wireless model is planar, with spatial vectors in $\mathbb R^2$. Bold lowercase symbols denote vectors, $\|\cdot\|$ is the Euclidean norm, and $\|f\|_{L^1(\mathbb R^2)}=\int_{\mathbb R^2}|f(\bm x)|\,\mathrm d\bm x$. Expectations and probabilities are denoted by $\mathbb E$ and $\mathbb P$, respectively. Table~\ref{tab:key_notations} lists the main notations.

\begin{table}[t]
	\centering
	\small
	\caption{Main notation.}
	\vspace*{-2mm}
	\label{tab:key_notations} 
	\setlength{\tabcolsep}{4pt}
\resizebox{\columnwidth}{!}{
	\begin{tabular}{ll}
		\toprule
		Symbol & Definition \\
		\midrule
		$\lambda,\bm J,S$ & User intensity, flux, and population source \\
		$N,p$ & Total expected population and normalized demand density \\
		$\Phi_k,\Psi_k$ & Baseline tier-$k$ points and active counting measure \\
		$\lambda_k,\lambda_{\mathrm a,k}$ & Baseline and conditional active intensity \\
		$p_{\mathrm a,k}$ & Conditional tier-$k$ activation probability \\
		$P_k,\mathcal W_k$ & Transmit power and association weight \\
		$\alpha,\gamma_k,\sigma^2$ & Path-loss exponent, SINR threshold, and noise power \\
		$\mathcal A_k,A_k$ & Local and network-average tier association probability \\
		$q,P_{\mathrm{cov}}$ & Local and demand-weighted SINR coverage \\
		$F_k,\chi_{j,k}$ & Candidate-coverage and exclusion/interference kernels \\
		$\mathcal G_j,\mathcal H_j$ & Local and demand-weighted response kernels \\
		$\mathcal Q,\mathcal P$ & Local and demand-weighted performance functionals \\
		\bottomrule
	\end{tabular}
}
	\vspace*{-3mm}
\end{table}

\vspace*{-1mm}
\section{System Model}\label{sec:system_model} 

\begin{figure}[!t]
	\centering
	\includegraphics[width=0.99\columnwidth]{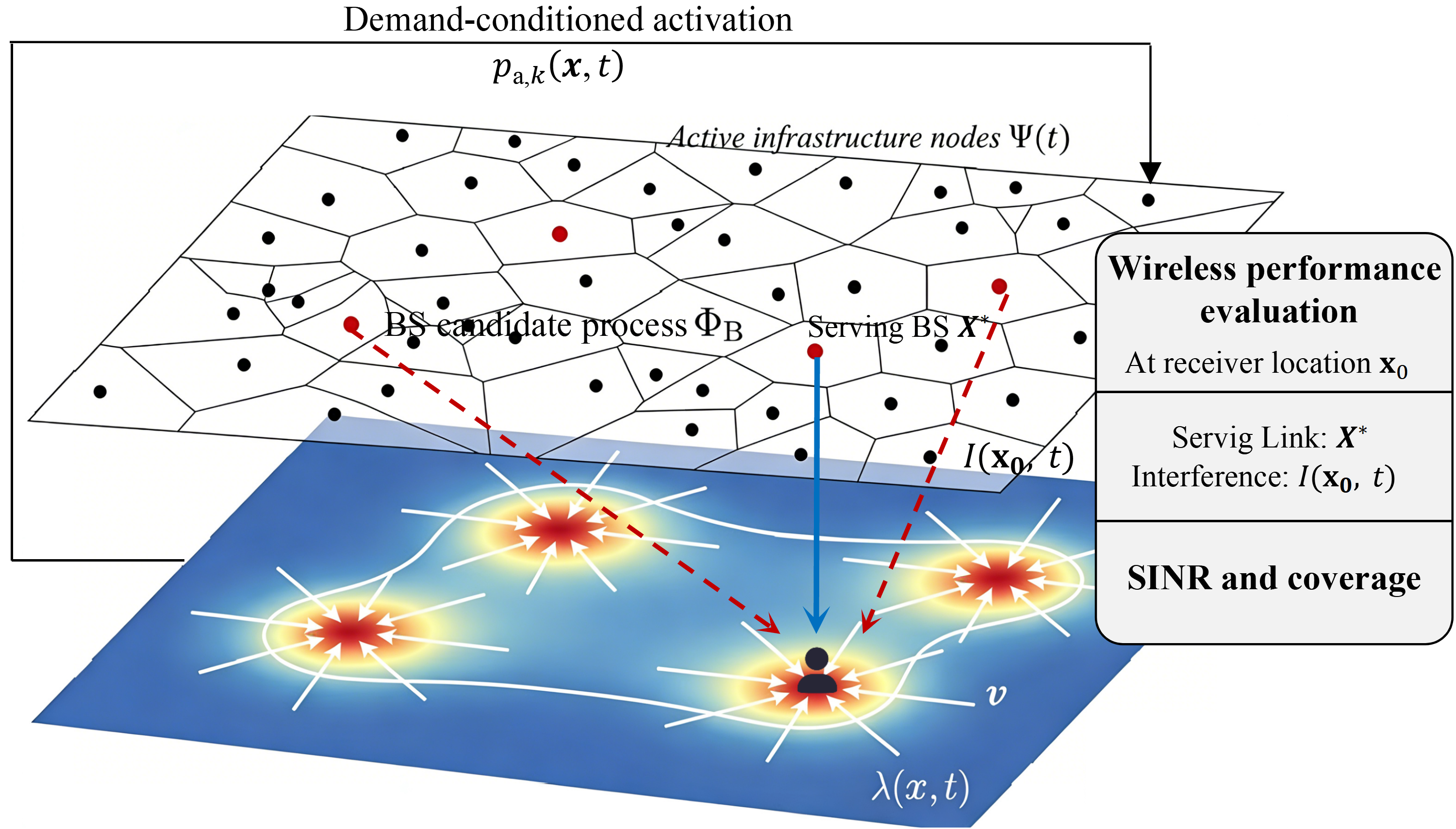}
	\vspace*{-7mm}
	\caption{Demand-field evolution, conditional network activation, and wireless performance evaluation.}
	\label{fig:system_model_part2} 
	\vspace*{-5mm}
\end{figure}

We consider a planar wireless network in which an evolving continuum field is coupled to a random measure of active BSs. Although the F-STSG framework accommodates different spatially distributed quantities, we specialize the field to mobile-user intensity in this paper. The resulting demand field influences wireless coverage through two coupled mechanisms: it determines the spatial distribution of users over which coverage is evaluated, and it governs the conditional activation of BSs while their baseline locations remain unchanged. This field--measure coupling is illustrated in Fig.~\ref{fig:system_model_part2}.

\vspace*{-1mm}
\subsection{Demand Field and Random Network Measure}\label{sec:model_review} 

Let $\lambda(\bm{x},t)\geq 0$ denote the intensity of mobile users at $\bm{x}\in\mathbb{R}^2$ and time $t$. We assume that its total mass is finite and positive, and define
\begin{equation} 
	\begin{aligned}
		N(t)&\triangleq\int_{\mathbb{R}^2}\lambda(\bm{x},t)\,\mathrm{d}\bm{x},\\
		p(\bm{x},t)&\triangleq\frac{\lambda(\bm{x},t)}{N(t)},\qquad 0<N(t)<\infty.
	\end{aligned}
	\label{eq:demand_normalization}
\end{equation}
Here $N(t)$ is the expected number of users and $p(\bm{x},t)$ is the spatial probability density of a user sampled from the demand field. The intensity $\lambda$ is measured in users per unit area, and it represents service demand through the spatial distribution of users.

For a macroscopic velocity field $\bm{v}(\bm{x},t)$, define the user flux $\bm{J}(\bm{x},t)=\lambda(\bm{x},t)\bm{v}(\bm{x},t)$. The demand evolution satisfies
\begin{equation} 
	\partial_t\lambda(\bm{x},t)+\nabla\cdot\bm{J}(\bm{x},t)=S(\bm{x},t),
	\label{eq:demand_balance}
\end{equation}
where $S(\bm{x},t)$ is the net source term, which may represent user arrivals and departures when these processes are physically specified. With distance measured in meters and time in seconds, $\bm J$ has units of users per meter per second, while $S$ has units of users per square meter per second. Equation~\eqref{eq:demand_balance} constrains $S-\nabla\cdot\bm J=\partial_t\lambda$, but does not uniquely identify $\bm J$ and $S$ from the demand field alone. The canonical minimum-energy reconstruction in \cite{Dong2026FSTSGIoTJ} provides one admissible flux representation under prescribed balance and boundary conditions, and it need not coincide with the actual microscopic user flow. Our coverage analysis depends on the prescribed demand trajectory, whereas the decomposition of its evolution into transport and source contributions depends on the chosen representation.

\begin{remark} 
	The F-STSG framework can represent different spatially distributed quantities, but this paper specializes $\lambda$ to mobile-user intensity. Other applications require corresponding field units, evolution equations, activation mappings, and performance metrics.
\end{remark}

The discrete network comprises $K$ infrastructure tiers. Each tier consists of BSs, with tier-$k$ point set $\Phi_k$ and baseline intensity $\lambda_k>0$. We assume that the $\Phi_k$ are independent homogeneous PPPs, independent of the prescribed demand field. Their superposition is $\Phi_{\mathrm{B}}=\bigcup_{k=1}^K\Phi_k$. The corresponding counting measure assigns to each Borel set $A\subseteq\mathbb{R}^2$ the number of points of $\Phi_{\mathrm{B}}$ in $A$.

\vspace*{-1mm}
\subsection{Demand-Conditioned Activation and Association}\label{sec:model_coupling} 

The field--measure coupling specifies how an evolving continuum field determines the conditional distribution of a discrete random network measure. Let $\lambda_t=\lambda(\cdot,t)$ denote the demand field at time $t$. The coupling is represented by the mapping
\begin{equation} 
	\lambda_t\longmapsto
	\mathcal{L}\bigl((\Psi_1(t),\ldots,\Psi_K(t))\mid\lambda_t\bigr),
	\label{eq:field_measure_mapping}
\end{equation}
where $\mathcal L$ denotes the conditional probability law of the tier-labeled active BS measures. The baseline BS locations remain fixed, while their activation probabilities depend on the prescribed demand field $\lambda_t$. The mapping specifies the conditional spatial distribution of active BSs at each time instant, without prescribing their joint activation law across different times. Accordingly, the present analysis characterizes instantaneous ensemble coverage and its evolution along the demand trajectory. Temporal statistics involving joint activation events, such as BS switching rates or coverage correlations, require an additional temporal coupling model.

For a BS $\bm{X}\in\Phi_k$, let $B_{\bm{X}}(t)\in\{0,1\}$ denote its activation indicator. The active tier-$k$ measure is
\begin{equation} 
	\Psi_k(t)=
	\sum_{\bm{X}\in\Phi_k}
	B_{\bm{X}}(t)\delta_{\bm{X}},
	\label{eq:active_random_measure}
\end{equation}
where $\delta_{\bm{X}}$ is the Dirac measure at $\bm{X}$. The aggregate active measure is $\Psi(t)=\sum_{k=1}^{K}\Psi_k(t)$.

Conditional on $\lambda_t$ and the baseline infrastructure, activation indicators are independent across BSs, with
\begin{equation} 
	\mathbb{P}\left(
	B_{\bm{X}}(t)=1\mid\lambda_t,\Phi_{\mathrm{B}}
	\right)
	=p_{\mathrm{a},k}(\bm{X},t).
	\label{eq:activation_probability}
\end{equation}
The activation probability is determined by the local demand through a prescribed mapping. For on-demand tiers, we adopt
\begin{equation} 
	p_{\mathrm{a},k}(\bm{x},t)=
	\frac{1}{
		1+\exp\left(
		-\beta(\lambda(\bm{x},t)-\lambda_{\mathrm{th}})
		\right)},
	\label{eq:activation_rule}
\end{equation}
where $\lambda_{\mathrm{th}}$ is the user-intensity threshold and $\beta>0$ is the activation sensitivity, with units inverse to those of $\lambda$. We take tier 1 as permanently active, with $p_{\mathrm{a},1}\equiv1$, and apply \eqref{eq:activation_rule} to the designated on-demand tiers.

Since the baseline tiers are independent homogeneous PPPs, conditional independent thinning yields inhomogeneous Poisson processes with intensity measures
\begin{equation} 
	\begin{aligned}
		\mathbb{E}\left[
		\Psi_k(t)(\mathrm{d}\bm{x})\mid\lambda_t
		\right]
		&=\lambda_{\mathrm{a},k}(\bm{x},t)
		\,\mathrm{d}\bm{x},\\
		\lambda_{\mathrm{a},k}(\bm{x},t)
		&=\lambda_kp_{\mathrm{a},k}(\bm{x},t).
	\end{aligned}
	\label{eq:conditional_active_intensity}
\end{equation}

The conditional law can be characterized by its Laplace functional. For any nonnegative measurable function $f$ with compact support,
\begin{equation} 
	\begin{aligned}
		&\mathbb{E}\left[
		\exp\left(-\int f(\bm{x})\Psi_k(t)(\mathrm{d}\bm{x})\right)
		\Bigm|\lambda_t\right]\\
		&\quad=
		\exp\left[
		-\int_{\mathbb{R}^2}
		\left(1-\exp ({-f(\bm{x})})\right)
		\lambda_{\mathrm{a},k}(\bm{x},t)
		\,\mathrm{d}\bm{x}
		\right].
	\end{aligned}
	\label{eq:conditional_laplace}
\end{equation}
This relation characterizes the demand-conditioned random geometry used in the subsequent association and interference analysis.

Let $\mathcal K(\bm X)\in\{1,\ldots,K\}$ denote the tier of an infrastructure point $\bm X$. A receiver at $\bm x$ associates with the active point that maximizes biased average received power:
\begin{equation} 
	\bm X^*(\bm x,t)=\arg \max\limits_{\bm X\in\operatorname{supp}\Psi(t)}
	P_{\mathcal K(\bm X)}\mathcal W_{\mathcal K(\bm X)}
	\|\bm x-\bm X\|^{-\alpha},
	\label{eq:assoc_rule}
\end{equation}
where $P_k>0$ and $\mathcal W_k>0$ are the tier-$k$ transmit power and dimensionless association weight. The path-loss exponent $\alpha>2$ is common to all tiers. The association rule uses average received power and does not depend on instantaneous fading.

\subsection{SINR and Demand-Weighted Coverage}\label{sec:model_phy} 

For the coverage analysis, we adopt a common power-law path loss $\ell_k(r)=r^{-\alpha}$ with $\alpha>2$ for all tiers, using a common reference unit for distance. All active BSs are assumed to transmit on the considered resource. The channel power gains $h_{\bm{X}}$ are independent unit-mean exponential random variables, corresponding to Rayleigh fading, and are independent of the point processes. Let $\sigma^2\geq0$ denote receiver noise power. For a user at $\bm{x}$, the aggregate interference is
\begin{equation} 
	I(\bm{x},t)=\sum_{\bm{X}\in\operatorname{supp}\Psi(t)\setminus\{\bm{X}^{*}\}}
	P_{\mathcal{K}(\bm{X})}h_{\bm{X}}
	\ell_{\mathcal{K}(\bm{X})}(\|\bm{x}-\bm{X}\|),
	\label{eq:interference_def}
\end{equation}
and the SINR is
\begin{equation} 
	\mathrm{SINR}(\bm{x},t)=
	\frac{P_{k^{*}}h_{\bm{X}^{*}}\ell_{k^{*}}(\|\bm{x}-\bm{X}^{*}\|)}
	{I(\bm{x},t)+\sigma^2},
	\label{eq:sinr_def}
\end{equation}
where $k^{*}=\mathcal{K}(\bm{X}^{*})$. 

For a tier-specific SINR threshold $\gamma_k>0$, define the local coverage probability conditioned on the demand field by
\begin{equation} 
	q(\bm{x},t)\triangleq
	\mathbb{P}\!\left(\mathrm{SINR}(\bm{x},t)>
	\gamma_{\mathcal{K}(\bm{X}^{*})}\mid\lambda_t\right).
	\label{eq:local_coverage_definition}
\end{equation}
The probability averages over the active network and fading for a receiver at $\bm{x}$. Under the ideal Gaussian-interference link model, $\gamma_k$ corresponds to the spectral-efficiency threshold $\log_2(1+\gamma_k)$ bits/s/Hz. A user location sampled from $p(\cdot,t)$ is taken to be independent of the network realization conditional on $\lambda_t$.

The demand-weighted network coverage probability is
\begin{equation} 
	\begin{aligned}
		P_{\mathrm{cov}}(t)
		&\triangleq\int_{\mathbb{R}^2}p(\bm{x},t)q(\bm{x},t)\,\mathrm{d}\bm{x}\\
		&=\frac{1}{N(t)}\int_{\mathbb{R}^2}\lambda(\bm{x},t)
		q(\bm{x},t)\,\mathrm{d}\bm{x}.
	\end{aligned}
	\label{eq:pcov_def_rigorous}
\end{equation}
The metric $P_{\mathrm{cov}}(t)$ represents the coverage probability of a user sampled according to the normalized demand density $p(\bm x,t)$. The demand field enters this metric in two distinct ways: it determines where coverage is evaluated through $p$, and it changes local wireless coverage through the active BS intensities in \eqref{eq:conditional_active_intensity}. Consequently, network-wide coverage can vary even when the propagation parameters and baseline BS locations remain unchanged. These two effects motivate the coverage-evolution analysis in Section~\ref{sec:coverage_evolution}.

\vspace*{-1mm}
\section{Conditional Coverage and Temporal Response}\label{sec:network_metrics} 

This section first derives association and SINR coverage expressions for the conditional Poisson network at a fixed demand state. It then characterizes the evolution of demand-weighted coverage along a prescribed demand trajectory and derives a nonlocal kernel relating active-BS intensity changes to local coverage response.

\vspace*{-1mm}
\subsection{Spatial Association and SINR Coverage}\label{sec:inhomogeneous_coverage} 

Let $\mathcal A_k(\bm x,t)$ denote the probability, conditional on the demand field $\lambda_t$, that a user at $\bm x$ associates with tier $k$. For a user sampled from $p(\cdot,t)$, the tier association probability is
\begin{equation} 
	A_k(t)=\frac{1}{N(t)}\int_{\mathbb R^2}
	\lambda(\bm x,t)\mathcal A_k(\bm x,t)\,\mathrm d\bm x.
	\label{eq:assoc_prob_general}
\end{equation}
Similarly, the coverage probability defined in \eqref{eq:pcov_def_rigorous} can be decomposed by serving tier as
\begin{equation} 
	P_{\mathrm{cov}}(t)=\sum_{k=1}^K A_k(t)P_{\mathrm c}^{(k)}(t),
	\label{eq:pcov_instantaneous}
\end{equation}
where $P_{\mathrm c}^{(k)}(t)$ is the probability of meeting the tier-$k$ SINR threshold conditional on association with tier $k$, defined when $A_k(t)>0$. A tier with $A_k(t)=0$ contributes zero to \eqref{eq:pcov_instantaneous}. These identities follow from averaging over user locations and serving-tier events. The spatial point-process model determines the local probabilities appearing in them.

We consider the planar conditional Poisson model in Section~\ref{sec:model_coupling}, with the common path-loss exponent $\alpha>2$, independent unit-mean exponential fading gains, and fixed positive association weights $\mathcal W_k$. Assume that the active intensities $\lambda_{\mathrm a,k}(\cdot,t)$ are measurable and bounded. At least one tier has an active intensity bounded below by a positive constant across $\mathbb R^2$, so that a serving BS exists almost surely. Given a candidate tier-$k$ serving station at $\bm y$ and a receiver at $\bm x$, write $r=\|\bm x-\bm y\|$ and define
\begin{equation} 
	C_{j,k}=\left(\frac{P_j\mathcal W_j}{P_k\mathcal W_k}\right)^{1/\alpha}.
	\label{eq:inhom_exclusion}
\end{equation}
The quantity $C_{j,k}r$ is the tier-$j$ exclusion radius imposed by biased association. For $r>0$ and $d>0$, let
\begin{equation} 
	\chi_{j,k}(r,d)=
	\begin{cases}
		1, & d<C_{j,k}r,\\[1mm]
		\displaystyle\frac{\gamma_kP_jr^\alpha}
		{P_kd^\alpha+\gamma_kP_jr^\alpha}, & d\ge C_{j,k}r.
	\end{cases}
	\label{eq:inhom_chi}
\end{equation}
Here $d$ is the distance from the receiver to a potential tier-$j$ transmitter. The first branch represents the association exclusion event, and the second gives the interference factor for Rayleigh fading. The zero-distance cases have no effect on the spatial integrals.

\begin{Proposition}\label{prop:inhom_coverage} 
	Conditioned on the demand field $\lambda_t$ and under the assumptions above, the tier-$k$ association probability at $\bm x$ is
	\begin{equation} 
		\begin{aligned}
			\mathcal A_k(\bm x,t)=&\int_{\mathbb R^2}
			\lambda_{\mathrm a,k}(\bm y,t)\\
			&\hspace*{-2mm}\times\exp\!\left(\! -\sum_{j=1}^K
			\int_{B(\bm x,C_{j,k}r)}\!\!
			\lambda_{\mathrm a,j}(\bm z,t)\,\mathrm d\bm z\! \right)\!
			\mathrm d\bm y,\!
		\end{aligned}
		\label{eq:inhom_association}
	\end{equation}
	where $B(\bm x,R)$ is the disk of radius $R$ centered at $\bm x$, and $r=\|\bm x-\bm y\|$ varies with the integration point $\bm y$. Define the candidate-coverage factor
	\begin{equation} 
		\begin{aligned}
			F_k(\bm x,\bm y,t)=\exp\!\Bigg(
			&-\frac{\gamma_k\sigma^2r^\alpha}{P_k}
			-\sum_{j=1}^K\int_{\mathbb R^2}
			\lambda_{\mathrm a,j}(\bm z,t)\\
			&\qquad\times\chi_{j,k}\bigl(r,\|\bm x-\bm z\|\bigr)
			\,\mathrm d\bm z\Bigg).
		\end{aligned}
		\label{eq:inhom_F}
	\end{equation}
	Then the local SINR coverage probability is
	\begin{equation} 
		q(\bm x,t)=\sum_{k=1}^K\int_{\mathbb R^2}
		\lambda_{\mathrm a,k}(\bm y,t)F_k(\bm x,\bm y,t)
		\,\mathrm d\bm y,
		\label{eq:inhom_q}
	\end{equation}
	and the demand-weighted coverage probability is
	\begin{equation} 
		P_{\mathrm{cov}}(t)=\frac{1}{N(t)}
		\int_{\mathbb R^2}\lambda(\bm x,t)q(\bm x,t)
		\,\mathrm d\bm x.
		\label{eq:inhom_P}
	\end{equation}
\end{Proposition}

\begin{proof}
	See Appendix~\ref{app:proof_inhom_coverage}.
\end{proof}

Proposition~\ref{prop:inhom_coverage} retains the spatially varying active intensity in both serving-BS selection and interference evaluation. The factor $F_k$ combines the candidate-serving contribution with the exclusion and fading-averaged interference effects of the remaining active network. Thus, changes in demand can alter the local coverage map $q(\bm x,t)$ through spatially nonuniform activation, even when all propagation parameters remain fixed. For spatially constant active intensities, the local association probabilities become translation invariant, and the interference-limited specialization reduces to the homogeneous Poisson expressions in Appendix~\ref{app:performance_derivation}.

\vspace*{-2mm}
\subsection{Coverage Evolution along Demand Dynamics}\label{sec:coverage_evolution} 

Proposition~\ref{prop:inhom_coverage} characterizes coverage at a fixed demand state but does not directly explain its temporal variation. Along a differentiable demand trajectory, coverage changes through two coupled mechanisms: the redistribution of user demand changes the weighting of local coverage, while demand-dependent activation modifies the local coverage itself. We characterize these effects by differentiating the demand-weighted coverage functional and expressing the infrastructure response through a spatial sensitivity kernel.

\begin{Theorem}\label{thm:coverage_evolution} 
	Suppose that $0<N(t)<\infty$ and that $\lambda$, $\bm J$ and $S$ satisfy the population-balance equation \eqref{eq:demand_balance} on $\mathbb R^2$. Assume that $t\mapsto\lambda(\cdot,t)$ is differentiable in $L^1(\mathbb R^2)$, that $S(\cdot,t)\in L^1(\mathbb R^2)$, and that the fields admit the integration-by-parts operations below, with	
	\begin{equation*}
		\int_{\mathbb R^2}|\bm J\cdot\nabla q|\,\mathrm d\bm x<\infty.
	\end{equation*}
	For $B_R=B(\bm0,R)$, assume that both boundary fluxes vanish as $R\to\infty$:
	\begin{equation*}
		\int_{\partial B_R}\bm J\cdot\bm n\,\mathrm ds\to0,
		\qquad
		\int_{\partial B_R}q\bm J\cdot\bm n\,\mathrm ds\to0,
	\end{equation*}
	where $\bm n$ is the outward unit normal and $\mathrm ds$ is arc-length measure. Assume also that, for each tier $j$, the difference quotients of $\lambda_{\mathrm a,j}(\cdot,t)$ converge in $L^1(\mathbb R^2)$ to $\partial_t\lambda_{\mathrm a,j}(\cdot,t)$, and that differentiation of \eqref{eq:inhom_F} and \eqref{eq:inhom_q} under their integrals is justified by integrable dominating functions.  The transmit powers, biases, path-loss exponent, SINR thresholds, noise power, and activation parameters are fixed in time. Then
	\begin{equation} 
		\begin{aligned}
			\frac{\mathrm dP_{\mathrm{cov}}}{\mathrm dt}
			\!=\! \frac{1}{N(t)}\int_{\mathbb R^2} \!\!
			\Big(&\bm J \! \cdot \! \nabla q \!+ \! \lambda\,\partial_tq
			\!+\!S\bigl(q\! -\! P_{\mathrm{cov}}\bigr)\Big) \,\mathrm d\bm x,\!
		\end{aligned}
		\label{eq:cov_balance}
	\end{equation}
	where all fields in the integral are evaluated at $(\bm x,t)$. The local coverage derivative is
	\begin{equation} 
		\partial_tq(\bm x,t)=\sum_{j=1}^K\int_{\mathbb R^2}
		\mathcal G_j(\bm x,\bm z,t)
		\partial_t\lambda_{\mathrm a,j}(\bm z,t)
		\,\mathrm d\bm z,
		\label{eq:cov_local_response}
	\end{equation}
	with the response kernel
	\begin{align} 
			\mathcal G_j(\bm x,\bm z,t)
			=& F_j(\bm x,\bm z,t) - \sum_{k=1}^K \int_{\mathbb R^2}
			\lambda_{\mathrm a,k}(\bm y,t)
			F_k(\bm x,\bm y,t) \nonumber \\
			&\times\chi_{j,k}\bigl(
			\|\bm x-\bm y\|,\|\bm x-\bm z\|\bigr)
			\,\mathrm d\bm y.
		\label{eq:cov_response_kernel}
	\end{align}
	For a tier using the sigmoid activation rule \eqref{eq:activation_rule},
	\begin{align} 
			\partial_t\lambda_{\mathrm a,j}(\bm z,t)
			=&\lambda_j\beta\,p_{\mathrm a,j}(\bm z,t)
			\bigl(1-p_{\mathrm a,j}(\bm z,t)\bigr) \nonumber \\
			&\times\bigl(S(\bm z,t)-\nabla\cdot\bm J(\bm z,t)\bigr).
		\label{eq:activation_rate}
	\end{align}
	For a permanently active tier, $\partial_t\lambda_{\mathrm a,j}=0$.
\end{Theorem}

\begin{proof}
	See Appendix~\ref{app:proof_cov_evolution}.
\end{proof}

Equation~\eqref{eq:cov_balance} separates coverage evolution into demand transport, changes in local wireless coverage, and population sources. The kernel $\mathcal G_j(\bm x,\bm z,t)$ describes the sensitivity of coverage at $\bm x$ to a change in tier-$j$ active intensity at $\bm z$. Its first term represents the candidate-serving contribution, while its second captures association exclusion and interference competition. The response is spatially nonlocal and may have either sign. Since $0\! \le\!  F_j\! \le\! 1$ and the magnitude of the competing term is bounded by $q(\bm x,t)\! \le\! 1$, we obtain $|\mathcal G_j|\! \le\! 1$ and
\begin{equation} 
	|\partial_tq(\bm x,t)|\le
	\sum_{j=1}^K\bigl\|\partial_t\lambda_{\mathrm a,j}(\cdot,t)\bigr\|_{L^1(\mathbb R^2)}.
	\label{eq:cov_response_bound}
\end{equation}
Thus, integrable changes in active BS intensity induce a bounded instantaneous local coverage response.

Theorem~\ref{thm:coverage_evolution} assumes vanishing boundary fluxes on the expanding full-plane domain. For a finite observation region, boundary transport must instead be retained.

\begin{Corollary}\label{cor:finite_domain_evolution} 
	Let $\Omega\subset\mathbb R^2$ be a bounded Lipschitz domain, and define $N_\Omega(t)=\int_\Omega\lambda(\bm x,t)\,\mathrm d\bm x>0$ and $P_{\mathrm{cov},\Omega}(t)=N_\Omega(t)^{-1}\int_\Omega\lambda(\bm x,t)q(\bm x,t)\,\mathrm d\bm x$. Suppose that \eqref{eq:demand_balance} holds in $\Omega$, and the fields are sufficiently regular for differentiation under the integrals and the divergence theorem, with an integrable normal trace of $\bm J$ on $\partial\Omega$. Then
	\begin{align} 
			\dot P_{\mathrm{cov},\Omega}
			& =\frac{1}{N_\Omega}\bigg(
			\int_\Omega\bm J\cdot\nabla q\,\mathrm d\bm x
			+\int_\Omega\lambda\,\partial_tq\,\mathrm d\bm x  \nonumber \\
			& \hspace*{-6mm}+\! \int_\Omega\! S(q\! -\! P_{\mathrm{cov},\Omega})\,\mathrm d\bm x 
			-\! \int_{\partial\Omega}\! (q\! -\! P_{\mathrm{cov},\Omega})
			\bm J\cdot\bm n\,\mathrm ds\! 
			\bigg),
		\label{eq:real_trace_finite_domain}
	\end{align}
	where $\bm n$ is the outward unit normal on $\partial\Omega$. The local coverage $q$ retains the full-plane wireless model, including serving and interfering BSs outside $\Omega$.
\end{Corollary}

\begin{proof}
	Differentiate $P_{\mathrm{cov},\Omega}$ and substitute $\partial_t\lambda=S-\nabla\cdot\bm J$. Applying the divergence theorem to the numerator and the regional demand mass $N_\Omega$ yields the boundary term.
\end{proof}

The boundary term accounts for demand transport across the observation-region boundary relative to the regional average coverage. The transport, source, and boundary contributions in \eqref{eq:real_trace_finite_domain} are defined with respect to an admissible flux--source representation satisfying \eqref{eq:demand_balance}. Different representations may redistribute these contributions, but their combined contribution remains consistent with the same coverage derivative when the demand evolution and boundary balance are preserved.

The same kernel gives the first variation with respect to the demand field at a fixed time. Let $\mathcal D$ denote the set of sigmoid-activated tiers and write $p_{\mathrm a,j}=g_j(\lambda)$ for $j\in\mathcal D$. Define $\mathcal Q[\lambda](\bm x)=q(\bm x)$ and $\mathcal P[\lambda]=N^{-1}\int\lambda q\,\mathrm d\bm x$. 

Fix a time $t$ and omit the explicit time dependence in the following analysis. Consider a bounded, compactly supported perturbation $h$ and restrict $\varepsilon$ to values satisfying $\lambda+\varepsilon h\geq0$. The resulting feasible directional derivative of the conditional coverage field is
\begin{equation} 
	\begin{aligned}
		D\mathcal Q[\lambda]h(\bm x)
		={}\sum_{j\in\mathcal D}\int_{\mathbb R^2}
		\mathcal G_j(\bm x,\bm z)
		\lambda_j g'_j(\lambda(\bm z))
		h(\bm z)\,\mathrm d\bm z.
	\end{aligned}
	\label{eq:demand_to_local_sensitivity}
\end{equation}
The derivative is understood as one-sided when only one sign of $\varepsilon$ is admissible. For the network-level response, define the demand-weighted activation-response kernel
\begin{equation} 
	\mathcal H_j(\bm z)
	=\int_{\mathbb R^2}\lambda(\bm x)
	\mathcal G_j(\bm x,\bm z)\,\mathrm d\bm x.
	\label{eq:network_response_kernel}
\end{equation}
The first variation of network-wide coverage is then
\begin{align} 
		D\mathcal P[\lambda]h
		&=\frac{1}{N}\int_{\mathbb R^2}
		h(\bm z)\bigg(q(\bm z)-P_{\mathrm{cov}} \nonumber \\
		& \quad +\sum_{j\in\mathcal D}\lambda_jg'_j(\lambda(\bm z))
		\mathcal H_j(\bm z)\bigg)\,\mathrm d\bm z.
	\label{eq:demand_weighted_first_variation}
\end{align}
For the sigmoid rule, $g'_j(u)=\beta g_j(u)(1-g_j(u))$. Equation~\eqref{eq:demand_weighted_first_variation} connects demand perturbations to network-wide coverage through two distinct channels: a direct change in demand weighting and an indirect change in the conditional active-BS intensities. The indirect channel is governed by the nonlocal kernel in \eqref{eq:cov_response_kernel}, which accounts for both serving opportunities and association--interference competition. The same kernel also determines the marginal coverage value of active-BS intensity used in Section~\ref{sec:spatial_implications}. Thus, demand sensitivity and budget-constrained activation analysis are derived from a common spatial response operator. The derivations of
\eqref{eq:demand_to_local_sensitivity} and \eqref{eq:demand_weighted_first_variation} are provided in Appendix~\ref{app:first_variation}.

\section{Spatial Reconfiguration and Field--Measure Interaction}\label{sec:spatial_implications} 

Section~\ref{sec:coverage_evolution} establishes how changes in active-BS intensity affect local coverage. We now use this response to study spatial activation under a fixed expected BS budget and the finite interaction between demand redistribution and infrastructure reconfiguration. The analysis retains the conditional Poisson model of Section~\ref{sec:system_model}, while allowing counterfactual activation configurations beyond the original sigmoid rule.

\subsection{Budget-Constrained Spatial Activation}\label{sec:budget_activation} 

At a fixed demand state, the marginal coverage value of active intensity provides a first-order criterion for budget-preserving spatial reallocation. Suppress time dependence and let $\bm a=(a_1,\ldots,a_K)$ denote the active-intensity fields, where $a_j(\bm z)=\lambda_{\mathrm a,j}(\bm z)$ and $0\leq a_j(\bm z)\leq\lambda_j$. Let $q_{\bm a}(\bm x)$ be the local coverage probability in \eqref{eq:inhom_q} evaluated at $\bm a$. For the fixed normalized demand density $p=\lambda/N$, define
\begin{equation} 
	\mathcal P(p,\bm a)=\int_{\mathbb R^2}p(\bm x)q_{\bm a}(\bm x)\,\mathrm d\bm x.
	\label{eq:policy_performance}
\end{equation}
Thus, $\mathcal P(p,\bm a)$ coincides with $P_{\mathrm{cov}}$ when $p=\lambda/N$ and $\bm a$ is generated by the original demand-dependent activation rule. In particular, the notation $\mathcal P[\lambda]$ introduced earlier represents the composition $\mathcal P(\lambda/N,\bm a[\lambda])$, where $\bm a[\lambda]$ denotes the active-intensity fields induced by $\lambda$. By treating $p$ and $\bm a$ as independent arguments, $\mathcal P(p,\bm a)$ also accommodates counterfactual infrastructure configurations at fixed demand.

Consider a bounded measurable control region $\Omega_{\mathrm c}\subset\mathbb R^2$ with $0<|\Omega_{\mathrm c}|<\infty$. For an adjustable tier $j$, its expected active-BS budget is
\begin{equation} 
	\int_{\Omega_{\mathrm c}}a_j(\bm z)\,\mathrm d\bm z=\mathcal B_j,
	\qquad 0<\mathcal B_j<\lambda_j|\Omega_{\mathrm c}|.
	\label{eq:activation_budget}
\end{equation}
Here $|\Omega_{\mathrm c}|$ denotes the area of the control region and $\mathcal B_j$ is the prescribed expected number of active tier-$j$ BSs within it. All other tier intensities and the active intensity outside $\Omega_{\mathrm c}$ remain fixed. At least one permanently active tier retains a positive spatially uniform intensity, ensuring that a serving BS exists almost surely.

Define the marginal coverage value of tier-$j$ active intensity as
\begin{equation} 
	V_j[\bm a](\bm z)=\int_{\mathbb R^2}p(\bm x)\mathcal G_j[\bm a](\bm x,\bm z)\,\mathrm d\bm x
	=\frac{\mathcal H_j[\bm a](\bm z)}{N},
	\label{eq:marginal_coverage_value}
\end{equation}
where $\mathcal G_j[\bm a]$ and $\mathcal H_j[\bm a]$ are the response kernels in \eqref{eq:cov_response_kernel} and \eqref{eq:network_response_kernel}, respectively, evaluated at $\bm a$. Unlike the demand variation in \eqref{eq:demand_weighted_first_variation}, the variation considered below changes only active BS intensity.

\begin{Proposition}\label{prop:budget_activation} 
	Fix the demand density $p$ and all active-intensity fields except tier $j$. Let $\eta_j$ be a bounded measurable perturbation supported in $\Omega_{\mathrm c}$, satisfying $\int_{\Omega_{\mathrm c}}\eta_j(\bm z)\,\mathrm d\bm z=0$. Suppose that $a_j+s\eta_j$ satisfies the box constraints for every $s\in[0,1]$. Under the conditional Poisson assumptions of Proposition~\ref{prop:inhom_coverage}, the coverage change satisfies
	\begin{equation} 
			\mathcal P(p,\bm a+\bm\eta)-\mathcal P(p,\bm a)\!
			= \!\!\int_{\Omega_{\mathrm c}}V_j[\bm a](\bm z)\eta_j(\bm z)\,\mathrm d\bm z+R_j[\eta_j],
		\label{eq:activation_first_variation}
	\end{equation}
	where $\bm\eta$ has only its tier-$j$ component nonzero, and the finite-change remainder obeys
	\begin{equation} 
		|R_j[\eta_j]|\leq\frac{3}{2}\|\eta_j\|_{L^1(\Omega_{\mathrm c})}^2.
		\label{eq:activation_finite_remainder}
	\end{equation}
	Consequently, a strictly positive first-order variation guarantees a coverage improvement for all sufficiently small feasible perturbations in the same direction.
\end{Proposition}

\begin{proof}
	See Appendix~\ref{app:proof_budget_activation}.
\end{proof}

To interpret Proposition~\ref{prop:budget_activation}, consider two disjoint measurable regions $A,B\subset\Omega_{\mathrm c}$ of positive area. Transfer an expected number $\delta>0$ of active tier-$j$ BSs from $B$ to $A$ by setting
\begin{equation} 
	\eta_j(\bm z)=\delta\left(\frac{\mathbf 1_A(\bm z)}{|A|}-\frac{\mathbf 1_B(\bm z)}{|B|}\right),
	\label{eq:budget_transfer}
\end{equation}
where $\mathbf 1_A$ and $\mathbf 1_B$ denote the indicator functions of the two regions. If the transfer is feasible, Proposition~\ref{prop:budget_activation} yields
\begin{equation} 
	\Delta\mathcal P\geq\delta\bigl(\overline V_j(A)-\overline V_j(B)\bigr)-6\delta^2,
	\label{eq:budget_gain_bound}
\end{equation}
where $\Delta\mathcal P=\mathcal P(p,\bm a+\bm\eta)-\mathcal P(p,\bm a)$ and $\overline V_j(A)=|A|^{-1}\int_A V_j[\bm a](\bm z)\,\mathrm d\bm z$, with $\overline V_j(B)$ defined analogously. Therefore, regions with higher marginal coverage value are preferred destinations for budget-preserving activation transfers. When $\overline{V}_j(A)>\overline{V}_j(B)$, a feasible transfer is guaranteed to improve coverage if $0<\delta<\big(\overline{V}_j(A)-\overline{V}_j(B)\big)/6$. This sufficient condition accounts for the finite-change remainder. When it is not satisfied, the bound alone does not determine the sign of the actual coverage change.

\begin{Corollary}\label{cor:budget_stationarity} 
	Suppose that $a_j^*$ is a local maximizer of $\mathcal P(p,\bm a)$ in the $L^1(\Omega_{\mathrm c})$ topology over the feasible tier-$j$ intensity fields satisfying \eqref{eq:activation_budget} and $0\leq a_j\leq\lambda_j$, with all other tiers fixed. Then there exists a constant $\nu_j$ such that, almost everywhere in $\Omega_{\mathrm c}$,
	\begin{equation} 
		\begin{cases}
			V_j[\bm a^*](\bm z)\leq\nu_j, & a_j^*(\bm z)=0,\\
			V_j[\bm a^*](\bm z)=\nu_j, & 0<a_j^*(\bm z)<\lambda_j,\\
			V_j[\bm a^*](\bm z)\geq\nu_j, & a_j^*(\bm z)=\lambda_j.
		\end{cases}
		\label{eq:budget_stationarity}
	\end{equation}
	These conditions are necessary for local optimality, and they do not establish global optimality.
\end{Corollary}

Proof of Corollary~\ref{cor:budget_stationarity} is also given in Appendix~\ref{app:proof_budget_activation}.
The marginal value $V_j[\bm a](\bm z)$ accounts for the effect of activation at $\bm z$ on coverage across the entire demand distribution. It includes serving opportunities as well as changes in association and interference, and therefore need not follow the ordering of local demand intensity. Equation~\eqref{eq:budget_gain_bound} provides a sufficient condition for a feasible transfer from $B$ to $A$ to improve network-wide coverage, including an explicit allowance for the finite-change remainder.

\subsection{Finite-Change Field--Measure Interaction}\label{sec:finite_interaction} 

The preceding analysis holds the demand distribution fixed while varying the active infrastructure. We next examine their joint effect. Consider two normalized demand densities $p_0$ and $p_1$, and two admissible active-intensity configurations $\bm a_0$ and $\bm a_1$. Define the four counterfactual coverage values as $P_{uv}=\mathcal P(p_u,\bm a_v)$ for $u,v\in\{0,1\}$. The off-diagonal combinations are evaluations within the same conditional Poisson model and need not satisfy the original demand-dependent sigmoid rule.

Let $\Delta p=p_1-p_0$, $\Delta\bm a=\bm a_1-\bm a_0$, and $\Delta q=q_{\bm a_1}-q_{\bm a_0}$. The finite interaction is defined as
\begin{equation} 
	\Delta_{\mathrm{int}}P=P_{11}-P_{10}-P_{01}+P_{00}.
	\label{eq:interaction_definition}
\end{equation}

\begin{Proposition}\label{prop:finite_interaction} 
	Let $p_0,p_1$ be nonnegative probability densities on $\mathbb R^2$, and let $\bm a_0,\bm a_1$ satisfy the conditional Poisson assumptions of Proposition~\ref{prop:inhom_coverage}. Then the finite interaction admits the exact representation
	\begin{equation} 
		\Delta_{\mathrm{int}}P=\int_{\mathbb R^2}\Delta p(\bm x)\Delta q(\bm x)\,\mathrm d\bm x.
		\label{eq:interaction_exact}
	\end{equation}
	If, in addition, $\Delta a_j\in L^1(\mathbb R^2)$ for every tier and the interpolation $\bm a_s=\bm a_0+s\Delta\bm a$ is admissible for $s\in[0,1]$, then
	\begin{equation} 
		\begin{aligned}
			\Delta_{\mathrm{int}}P
			={}&\sum_{j=1}^K\int_0^1\int_{\mathbb R^2}
			\Delta a_j(\bm z)\\
			&\times\left(\int_{\mathbb R^2}
			\Delta p(\bm x)\mathcal G_j[\bm a_s](\bm x,\bm z)\,\mathrm d\bm x\right)
			\,\mathrm d\bm z\,\mathrm ds,
		\end{aligned}
		\label{eq:interaction_kernel_path}
	\end{equation}
	where $\mathcal G_j[\bm a_s]$ denotes the response kernel evaluated at the interpolated active-intensity field. Furthermore,
	\begin{equation} 
		\begin{aligned}
			|\Delta_{\mathrm{int}}P|
			&\leq\frac{1}{2}\|\Delta p\|_{L^1(\mathbb R^2)}
			\operatorname{osc}(\Delta q)\\
			&\leq\|\Delta p\|_{L^1(\mathbb R^2)}
			\sum_{j=1}^K\|\Delta a_j\|_{L^1(\mathbb R^2)},
		\end{aligned}
		\label{eq:interaction_bound}
	\end{equation}
	where $\operatorname{osc}(f)=\operatorname*{ess\,sup}f-\operatorname*{ess\,inf}f$ denotes the essential spatial oscillation of $f$.
\end{Proposition}

\begin{proof}
	See Appendix~\ref{app:proof_finite_interaction}.
\end{proof}

Equation~\eqref{eq:interaction_exact} isolates the finite interaction between demand redistribution and infrastructure-induced coverage changes. The conditional Poisson model enters through \eqref{eq:interaction_kernel_path}, which expresses this interaction using the nonlocal response kernel along admissible activation paths. This representation identifies how spatial activation changes contribute to the interaction through their serving and interference effects, while \eqref{eq:interaction_bound} bounds its magnitude.

\vspace*{-2mm}
\section{Numerical Evaluation}\label{sec:numerical_evaluation} 

This section evaluates spatial association and SINR coverage, the instantaneous coverage response, and the effects of spatial activation and demand transport. We use controlled demand fields and fields reconstructed from observed pNEUMA trajectories. The trajectory data specify demand inputs, while wireless association, activation, and SINR follow the conditional Poisson model of Section~II.

\emph{Numerical references:} Event-level Monte Carlo (MC) samples BS geometry, activation, association, and Rayleigh fading, while conditional MC analytically averages selected wireless randomness. Finite differences (FDs) of the analytical coverage functional check the time derivative. Confidence intervals use independent parent BS-network realizations as statistical units, with within-network user and fading samples averaged before variance estimation. All reported 95\% intervals are pointwise.

\emph{Simulation parameters:} The synthetic experiments use distances in km, time in hours, and demand intensities in users/km$^2$. The two PPP tiers have baseline densities $(\lambda_1,\lambda_2)=(0.8,3.2)$ BS/km$^2$, path-loss exponent $\alpha=4$, and unit-mean exponential fading. Tier~1 is always active, while tier~2 uses demand-dependent sigmoid activation unless specified otherwise.

\begin{table}[t]
	\centering
	\caption{Simulation parameters for Experiment A.}
	\vspace*{-2mm}
	\label{tab:repro_wireless} 
	\small
	\setlength{\tabcolsep}{4pt}
	\renewcommand{\arraystretch}{1.08}
	\begin{tabular}{ll}
		\toprule
		Configuration & Changes from default \\
		\midrule
		Default & Reference configuration \\
		Equal & $P_2=1,\ \mathcal W_2=1,\ \gamma_2=1,\ \sigma^2=0$ \\
		Biased & $\mathcal W_2=4,\ \gamma_1=0.5,\ \gamma_2=2$ \\
		Weak response & $\beta=0.015,\ \lambda_{\mathrm{th}}=25$ \\
		Strong response & $\beta=0.07,\ \lambda_{\mathrm{th}}=45$ \\
		No noise & $\sigma^2=0$ \\
		Always on & $p_{\mathrm a,2}\equiv1$ \\
		\bottomrule
	\end{tabular}
	\vspace*{-4mm}
\end{table}

The default configuration has transmit powers $(P_1,P_2)=(1,0.2)$ W, association weights $(\mathcal W_1,\mathcal W_2)=(1,2)$, SINR thresholds $(\gamma_1,\gamma_2)=(1,0.5)$, noise power $\sigma^2=0.02$ W, activation sensitivity $\beta=0.035$ km$^2$/user, and threshold $\lambda_{\mathrm{th}}=35$ users/km$^2$. Powers and noise follow a common normalized reference-loss convention without measurement-based RF calibration. Table~\ref{tab:repro_wireless} lists the parameter changes for the seven Experiment A configurations.
Experiment B uses threshold $35$ in both weak- and strong-response cases and $P_2=0.5$ in its biased case. In Experiment C, the hotspot-width sensitivity study adopts the biased power, association, and SINR configuration, with $\beta\in\{0.015,0.035,0.07\}$. The activation threshold is calibrated separately to maintain 51.2 expected active tier-2 BSs in $[-4,4]^2$ km$^2$. Experiment D uses the default wireless parameters for natural activation and recalibrates the threshold for matched-budget policies. Experiments E1 and E2 also use the default wireless parameters. 

The independently prescribed activation maps in Experiment C need not follow the sigmoid rule associated with their counterfactual demand distributions.
The final matched-domain validation in Experiment A uses 22784 independent parent BS-network realizations per wireless configuration, with consistent serving and interference domains in the analytical and MC evaluations. The original controlled Experiments B--D use 160 parent networks and 384 sampled users per realization. Their event-level MC evaluations use finite BS simulation windows, whereas the corresponding analytical calculations retain a homogeneous full-plane interference background through the Poisson generating functional. These window treatments are distinguished when interpreting the comparisons. Experiment C additionally includes a matched finite-domain coverage validation in which analytical and MC evaluations restrict serving candidates and interferers to the same 10-km disk.

\vspace*{-1mm}
\subsection{Conditional Coverage Validation} 

Experiment A evaluates the spatial association and SINR coverage expressions in Section~III-A against independent event-level MC simulations under matched spatial-domain and interference treatments. The evaluation covers local coverage along a receiver transect and demand-weighted coverage across seven wireless configurations, varying association bias, activation sensitivity, noise, and the tier-2 activity rule.

\begin{figure}[t]
\vspace*{-1mm}
	\centering
	\includegraphics[width=0.45\textwidth]{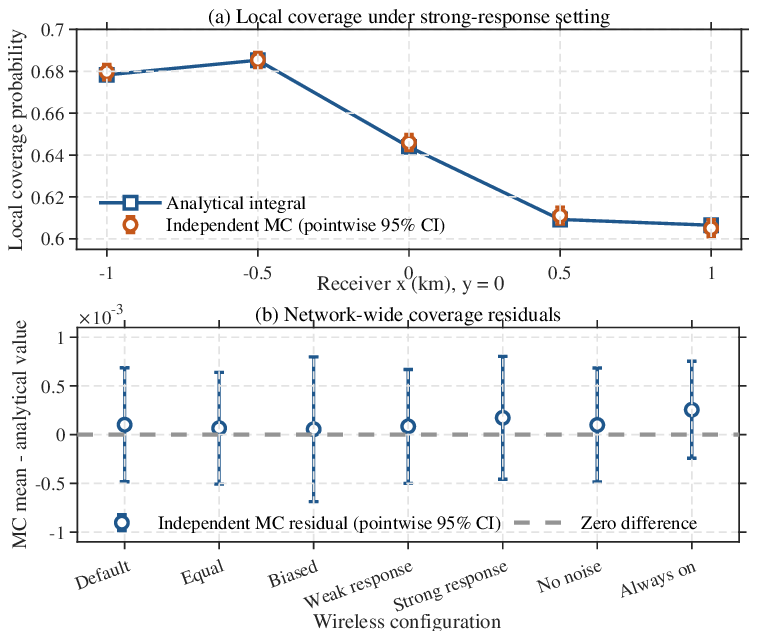}
	\vspace*{-5mm}
	\caption{Independent matched-domain coverage validation. (a) Local coverage along a receiver transect under the strong-response setting. (b) MC-minus-analytical coverage residuals across seven wireless configurations. Error bars denote pointwise 95\% MC confidence intervals.}
	\label{fig:eval_A} 
	\vspace*{-4mm}
\end{figure}

Fig.~\ref{fig:eval_A}(a) compares analytical and MC coverage at five receiver locations along $y=0$ under the strong-response setting. Fig.~\ref{fig:eval_A}(b) reports the MC-minus-analytical coverage residuals for all seven configurations, with pointwise 95\% MC confidence intervals. The intervals contain zero for all seven configurations, indicating agreement within the reported pointwise uncertainty. These results support the numerical consistency of the coverage expressions under the tested configurations.

\vspace*{-2mm}
\subsection{Coverage Evolution and Response Decomposition} 

Experiment B evaluates the coverage evolution and instantaneous response derived in Theorem~\ref{thm:coverage_evolution}. The response-kernel derivative is compared with centered FDs of the analytical coverage functional and independent event-level MC estimates. These comparisons examine the consistency of the analytical derivative and its agreement with random-network sampling. The contributions from demand transport, population sources, and infrastructure activation are examined separately.

The four configurations represent different demand-evolution and wireless settings. C denotes source-free, mass-conserving non-rigid transport of two Gaussian demand hotspots moving at distinct velocities, $(0.35,0.10)$ and $(-0.20,0.12)$~km/h. S uses the same initial demand field and transport velocities, but introduces component growth rates of $0.16$ and $-0.06$~h$^{-1}$, respectively. S biased retains the S demand trajectory while modifying the tier-2 transmit power, association bias, and SINR thresholds. Rigid denotes source-free translation of both hotspots at the common velocity $(0.35,0.10)$~km/h. Thus, C and Rigid provide two source-free references that distinguish non-rigid transport from rigid translation, while S and S biased examine the effects of population sources and wireless parameter changes, respectively.
\begin{figure}[t]
	\centering
	\includegraphics[width=0.9\columnwidth]{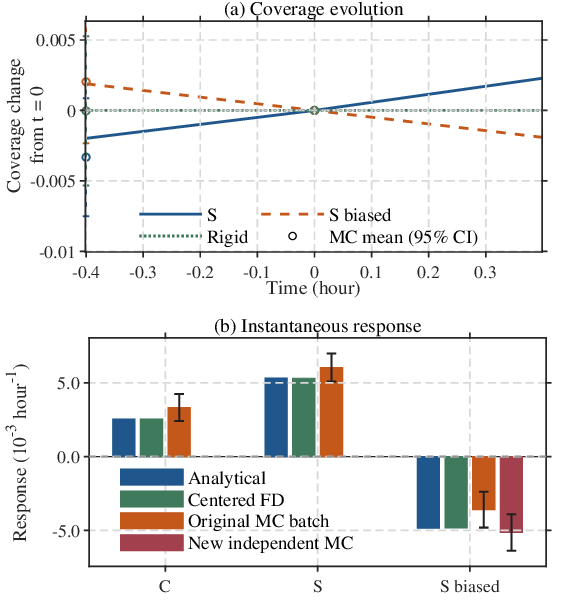}
	\vspace*{-5mm}
\caption{Coverage evolution and instantaneous response under controlled demand trajectories. (a) Analytical coverage changes relative to $t=0$, compared with paired MC estimates and pointwise 95\% confidence intervals. (b) Instantaneous response rates obtained from the analytical response kernel, centered FDs, and event-level MC simulations. C: source-free non-rigid transport; S: source-driven non-rigid transport; S biased: S with modified wireless parameters; Rigid: source-free rigid translation. Error bars indicate pointwise 95\% confidence intervals.}
	\label{fig:eval_B_validation} 
		\vspace*{-4mm}
\end{figure}

Fig.~\ref{fig:eval_B_validation}(a) shows that the source-driven (S) and biased (S biased) demand trajectories produce opposite coverage trends, whereas the rigid-motion case (Rigid) exhibits little change. The paired MC estimates follow these trends within their reported uncertainty, although the confidence intervals do not resolve every local coverage change.

Fig.~\ref{fig:eval_B_validation}(b) shows agreement between the analytical response-kernel derivative and centered FDs across the three configurations. Independent event-level MC estimates provide a stochastic comparison. For the biased configuration, the original and independent MC batches are shown separately. The independent batch of 11264 parent BS-network realizations gives $-0.005145\,\mathrm{h}^{-1}$, with a pointwise 95\% confidence interval of $[-0.006383,-0.003908]\,\mathrm{h}^{-1}$, containing the analytical prediction of $-0.004851\,\mathrm{h}^{-1}$.

\begin{figure}[t]
	\centering
	\includegraphics[width=0.9\columnwidth]{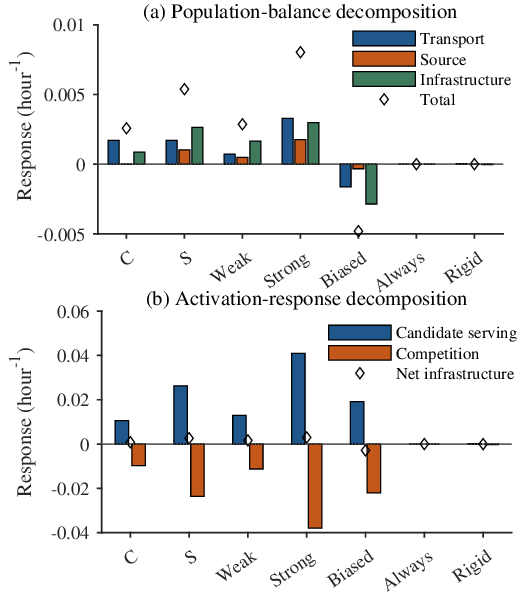}
	\vspace*{-5mm}
	\caption{Analytical decomposition of instantaneous coverage response across seven configurations. (a) Contributions from demand transport, population sources, and infrastructure activation, with diamonds indicating the total response. (b) Candidate-serving and association-exclusion/interference contributions to the infrastructure response, with diamonds indicating their net effect. All contributions are signed.}
	\label{fig:eval_B_decomposition} 
		\vspace*{-4mm}
\end{figure}

Fig.~\ref{fig:eval_B_decomposition}(a) decomposes the instantaneous coverage rate in \eqref{eq:cov_balance} into transport, source, and infrastructure contributions. The strong-response configuration exhibits the largest positive rate among the evaluated cases, whereas the biased configuration produces a negative rate. The contributions sum to the analytical coverage derivative, as indicated by the diamond markers.

Fig.~\ref{fig:eval_B_decomposition}(b) further separates the infrastructure response using \eqref{eq:cov_response_kernel}. Candidate-serving contributions are positive, while association-exclusion and interference contributions are negative in the evaluated configurations. Their partial cancellation substantially reduces the net infrastructure response, particularly in the strong-response configuration. Thus, increased serving opportunities do not necessarily translate into an equally large improvement in coverage.

The transport and source contributions depend on the prescribed population-balance representation, while the total coverage rate is determined by the demand trajectory and activation model.

\vspace*{-1mm}
\subsection{Spatial Alignment and Field--Measure Interaction} 

Experiment C investigates how the spatial relationship between demand and active-BS intensity affects wireless coverage. Building on Proposition~\ref{prop:finite_interaction}, we independently vary the normalized demand distribution and active-BS intensity to construct the counterfactual coverage values in \eqref{eq:interaction_definition}. This design separates demand-only, infrastructure-only, and interaction contributions to the finite coverage change. We then examine how spatial displacement and activation sensitivity affect coverage relative to aligned or uniformized activation. The counterfactual configurations are designed to isolate these effects and need not follow the original sigmoid activation rule.

\begin{figure}[t]
	\centering
	\includegraphics[width=0.9\columnwidth]{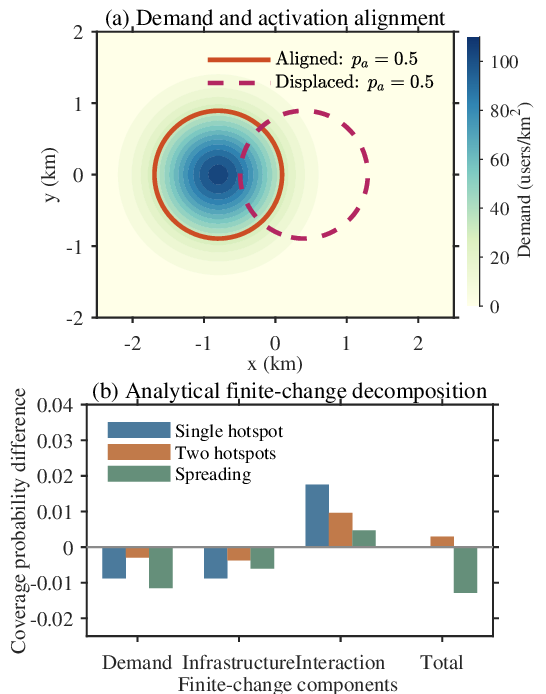}
	\vspace*{-5mm}
	\caption{Finite field--measure interaction under controlled counterfactual configurations. (a) Demand hotspot and aligned or displaced activation regions. (b) Decomposition of the finite coverage change into demand-only, infrastructure-only, and interaction contributions, together with the total change.}
	\label{fig:eval_C} 
		\vspace*{-4mm}
\end{figure}

\begin{figure}[t]
	\centering
	\includegraphics[width=0.9\columnwidth]{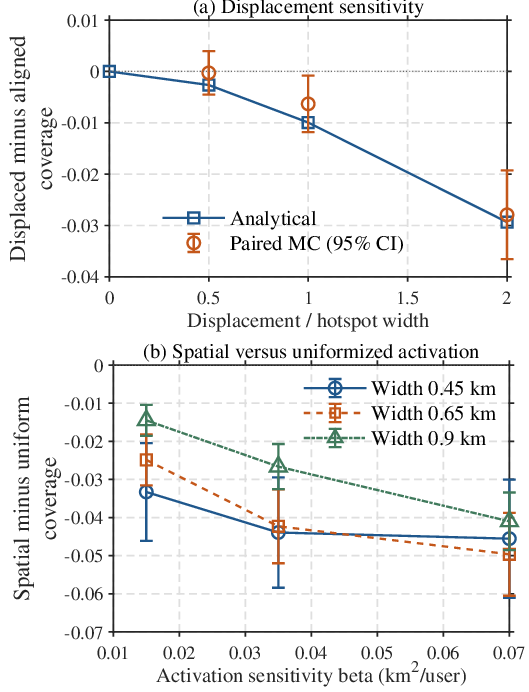}
		\vspace*{-5mm}
	\caption{Coverage sensitivity to spatial misalignment and demand heterogeneity. (a) Displaced-minus-aligned coverage versus normalized displacement. (b) Spatial-minus-uniformized coverage under different hotspot widths and activation sensitivities. Analytical predictions are compared with paired MC estimates; error bars denote pointwise 95\% confidence intervals.}
	\label{fig:eval_C_misalignment} 
		\vspace*{-4mm}
\end{figure}

Fig.~\ref{fig:eval_C}(a) illustrates the spatial relationship between the demand hotspot and the activation regions. Fig.~\ref{fig:eval_C}(b) shows that the interaction term can substantially change the net coverage response. In the single-hotspot case, the positive interaction offsets much of the negative demand-only and infrastructure-only contributions, leaving a small net change. The two-hotspot case produces a small positive total change, whereas spreading yields a negative total despite its positive interaction. By \eqref{eq:interaction_exact}, this interaction depends on the joint spatial effect of demand redistribution and infrastructure reconfiguration.

Fig.~\ref{fig:eval_C_misalignment}(a) further quantifies the effect of spatial displacement. The analytical coverage difference becomes more negative as the activation region moves away from the demand hotspot, with paired MC estimates providing a numerical comparison. In Fig.~\ref{fig:eval_C_misalignment}(b), spatially varying activation yields lower coverage than uniformized activation in all nine evaluated configurations. The coverage loss generally increases with activation sensitivity, while its magnitude also depends on hotspot width. Together, these results show that demand-responsive activation does not necessarily improve coverage: its effect depends on how the resulting activation pattern aligns with the spatial demand distribution.

When the active-intensity differences are integrable over $\mathbb R^2$, the representation in \eqref{eq:interaction_kernel_path} relates the finite interaction to the coverage-response kernel. Figs.~\ref{fig:eval_C} and~\ref{fig:eval_C_misalignment} provide complementary evidence: the first identifies the components of the finite coverage change, while the second characterizes sensitivity to spatial alignment and activation parameters.

An additional matched finite-domain validation compares analytical coverage with independent event-level MC, restricting both serving candidates and interferers to the same 10-km disk. Using 6784 parent BS-network realizations, all 40 analytical coverage values fall within their pointwise 95\% MC confidence intervals. The maximum absolute residual and confidence-interval half-width are $8.78\times10^{-4}$ and $2.85\times10^{-3}$, respectively. This absolute-coverage validation complements the paired spatial-comparison results in Fig.~\ref{fig:eval_C_misalignment}.

\vspace*{-1mm}

\subsection{Finite-Horizon Performance and Transport Assumptions} 

Experiment D evaluates demand-forecast accuracy and the resulting coverage performance over finite horizons. We compare persistence (M0), two equivalent first-order updates (M1/M2), frozen-transport extrapolation (M3), and a future-demand reference (M4). M0--M3 use historical demand fields, whereas M4 uses the actual future demand and serves as a reference rather than a causal predictor.

The historical inputs are cell densities $\rho^{(-2)}$, $\rho^{(-1)}$, and $\rho^{(0)}$ at $-0.2$, $-0.1$, and $0$\,h on a $64\times64$ grid over $[-4,4]^2$\,km$^2$. Each field has total mass $N_0=240$ and a 2\% uniform mass floor. With $\delta=0.1$\,h and forecast horizon $H\in\{0.2,0.6,1.2\}$\,h, the implemented updates are
\[
\begin{aligned}
	d&=\frac{3\rho^{(0)}-4\rho^{(-1)}+\rho^{(-2)}}{2\delta},
	\qquad
	\widetilde d=d-\langle d\rangle_{\mathrm{cells}},\\
	\rho_{\mathrm{M0}}(H)&=\rho^{(0)},\\
	\rho_{\mathrm{M1}}(H)&=\Pi_{N_0}(\rho^{(0)}+H\widetilde d),\\
	\rho_{\mathrm{M2}}(H)&=\Pi_{N_0}
	\bigl(\rho^{(0)}-H\operatorname{div}_h\bm J^0\bigr).
\end{aligned}
\]
Here $\langle d\rangle_{\mathrm{cells}}$ denotes the cellwise arithmetic mean. The nonnegative fixed-mass projection $\Pi_{N_0}$ is defined componentwise by
\[
	[\Pi_{N_0}(z)]_i=\max\{z_i-\theta,0\},
	\qquad
	\Delta x^2\sum_i[\Pi_{N_0}(z)]_i=N_0,
\]
where $i$ indexes the grid cells and $\theta$ is chosen to enforce the mass constraint. The flux $\bm J^0$ is reconstructed through a density-weighted Neumann problem with zero normal boundary flux, such that $-\operatorname{div}_h\bm J^0=\widetilde d$ up to numerical error. Thus, M1 and M2 implement the same first-order update through different computational paths.

M3 holds the reconstructed face velocity fixed while updating the flux from the evolving density:
\[
\bm J_f^n=\bm v_f^0\rho_{\mathrm{upwind},f}^{(n)},
\qquad
\rho^{(n+1)}=\rho^{(n)}-\Delta t_n\operatorname{div}_h\bm J^n.
\]
The first-order upwind scheme uses zero boundary flux, a Courant factor of $0.4$, and a maximum time step of $0.05$\,h. No source term, post-step clipping, or stepwise mass renormalization is applied in M3. Activation policies are constructed from the final predicted fields, with sigmoid thresholds recalibrated for matched-budget comparisons. Coverage is evaluated on a $25\times25$ receiver grid and interpolated to the demand-cell centers. Forecast coverage is weighted by predicted demand, whereas policy performance is evaluated under the same actual future demand for all methods.

\begin{figure}[t]
	\centering
	\includegraphics[width=\columnwidth]{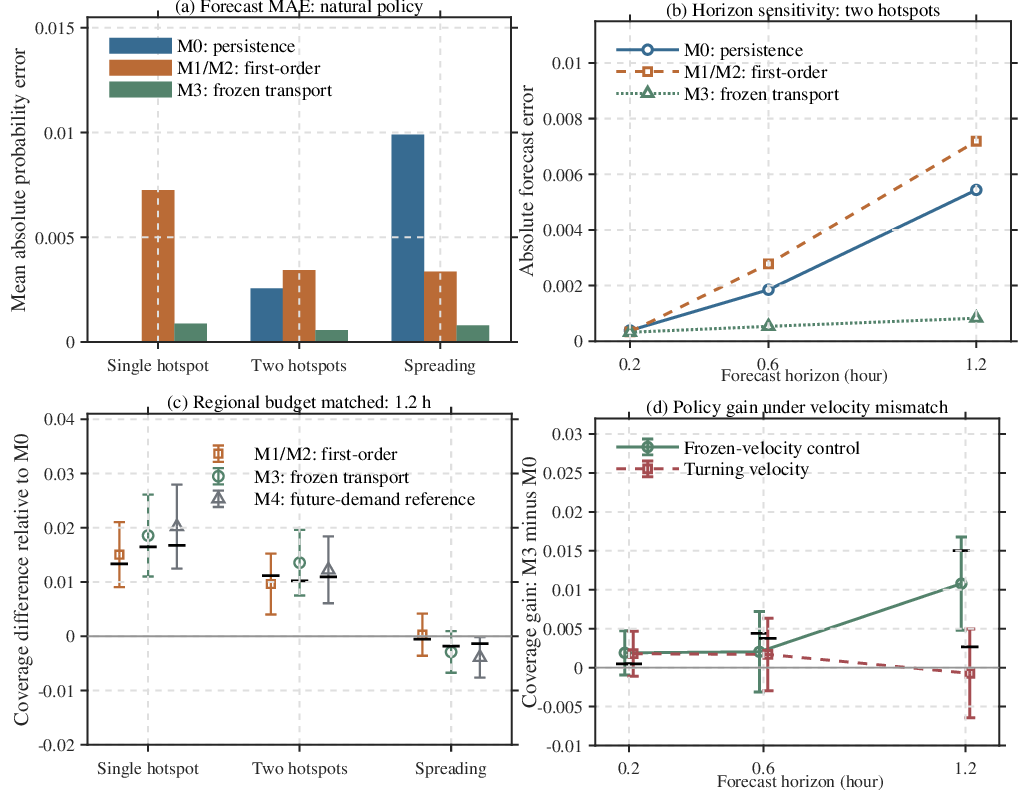}
	\vspace*{-7mm}
	\caption{Finite-horizon coverage evaluation. (a) Mean absolute coverage forecast error under three demand scenarios. (b) Forecast error versus prediction horizon in the two-hotspot scenario. (c) Actual-future coverage difference relative to M0 under matched expected regional activation budgets at $H=1.2$\,h. (d) Coverage gain of M3 relative to M0 under frozen and turning velocity fields. Error bars denote the reported MC uncertainty intervals, and black horizontal ticks indicate analytical estimates.}
	\label{fig:eval_D} 
	\vspace*{-4mm}
\end{figure}

Fig.~\ref{fig:eval_D}(a) shows that M3 achieves lower forecast errors than M1/M2 in all three scenarios. It also outperforms M0 in the two-hotspot and spreading cases, whereas persistence remains the most accurate in the single-hotspot case. Fig.~\ref{fig:eval_D}(b) shows that the errors of M0 and M1/M2 increase with the forecast horizon, while the M3 error varies less over the evaluated horizons.

Fig.~\ref{fig:eval_D}(c) evaluates the resulting activation policies under matched expected regional budgets and actual future demand. Positive coverage gains relative to M0 are observed in the single- and two-hotspot cases, whereas the spreading case provides no statistically resolved positive gain. The future-demand reference M4 is included for comparison and is not a coverage upper bound.

Fig.~\ref{fig:eval_D}(d) further shows the dependence of policy gain on transport assumptions. M3 achieves increasing coverage gains under frozen velocity, while turning velocity reduces the gain, with the $H=1.2$\,h estimate statistically indistinguishable from zero. These results distinguish forecast accuracy from activation performance and demonstrate the importance of velocity evolution for finite-horizon coverage prediction.

\vspace*{-1mm}
\subsection{Real-Trace Validation with pNEUMA Demand}\label{sec:real_trace_validation} 

The pNEUMA trajectories \cite{Barmpounakis2020} from October 29, October 30, and November 1, 2018, are aggregated onto a $20\times20$ grid at 5-s intervals and spatially smoothed to construct the demand field $\lambda(\bm x,t)$. Each vehicle is treated as one demand unit. The trajectories provide observed mobility inputs, not measured wireless coverage. Both analytical calculations and MC simulations use the same prescribed conditional Poisson network model.

\begin{figure}[b]
	\vspace*{-4mm}
	\centering
	\includegraphics[width=0.45\textwidth]{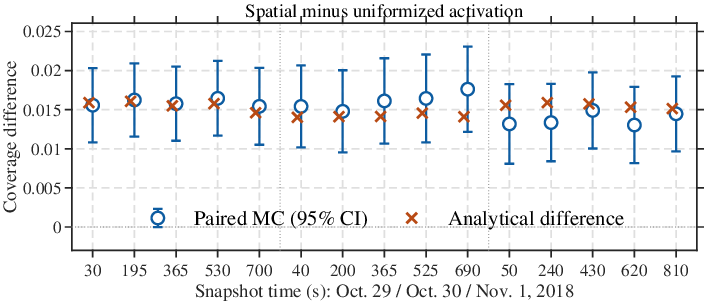}
	\vspace*{-5mm}
	\caption{Spatial-minus-uniform coverage under pNEUMA-derived demand. Analytical differences and paired event-level MC estimates with pointwise 95\% confidence intervals at 15 prespecified snapshots.}
	\label{fig:real_trace_E1} 
	\vspace*{-1mm}
\end{figure}

In Experiment E1 (\emph{snapshot performance}), we compare spatially varying activation with a uniformized tier-2 activation map having the same expected number of active BSs within the observation region. Fig.~\ref{fig:real_trace_E1} presents their demand-weighted coverage difference at 15 prespecified pNEUMA snapshots. The paired event-level MC experiment uses 512 independent BS-network realizations per session and 256 sampled users per realization. Association probabilities are checked separately using 7744 independent parent PPP realizations across the same snapshots, two activation policies, and two BS tiers.

Fig.~\ref{fig:real_trace_E1} shows positive analytical spatial-minus-uniform coverage differences at all 15 snapshots, ranging from 0.0140 to 0.0161. All 15 paired MC confidence intervals contain their analytical counterparts. Separately, the association-probability assessment uses 7744 independent parent PPP realizations and yields 60/60 pointwise interval inclusions relative to the matched finite-domain analytical values, with maximum absolute discrepancy $3.06\times10^{-3}$. The 60 checks span 15 snapshots, two policies, and two complementary serving tiers.

In Experiment E2 (\emph{coverage evolution}), five 5-s observation intervals are selected from each pNEUMA session, yielding 15 response tests. A centered 0.5-s finite-difference interval is used for the numerical response evaluation. Demand is interpolated between consecutive snapshots and extended by zero outside the observation region $\Omega$. Exterior active-BS intensities remain time-independent, with $\lambda_1$ for tier 1 and $\lambda_2p_{\mathrm{ext}}$ for tier 2, where $p_{\mathrm{ext}}=(1+\exp(\beta\lambda_{\mathrm{th}}))^{-1}$. The analytical model retains full-plane interference, whereas conditional MC samples BSs within a 14-km disk and incorporates exterior interference through the Poisson generating functional.

The finite-region response follows \eqref{eq:real_trace_finite_domain}, retaining regional normalization and boundary flux. Signed observed boundary crossings and a proportional source are incorporated into a canonical lowest-order Raviart--Thomas (RT0) flux reconstruction. The reconstructed quantities satisfy the prescribed population balance but should not be interpreted as independently measured vehicle-flow mechanisms.

\begin{figure}[b]
\vspace*{-4mm}
	\centering
	\includegraphics[width=0.9\columnwidth]{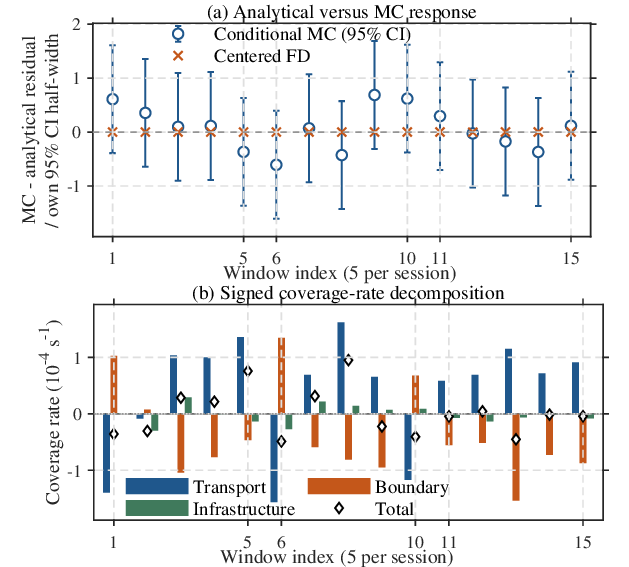}
	\vspace*{-4mm}
	\caption{Instantaneous coverage response under pNEUMA demand. (a) Differences between conditional MC and analytical responses, normalized by the corresponding MC 95\% confidence-interval half-widths. Blue circles with error bars denote MC estimates, and orange crosses denote centered analytical finite differences. (b) Signed transport, boundary, and infrastructure contributions; black diamonds indicate the total analytical response.}
	\label{fig:real_trace_E2} 
	\vspace*{-1mm}
\end{figure}

Fig.~\ref{fig:real_trace_E2}(a) compares analytical instantaneous responses with conditional MC estimates, normalized by their respective two-sided 95\% confidence-interval half-widths. All 15 final MC intervals contain the analytical predictions. Fourteen intervals use 5000 independent parent BS networks each, while the November 1, 240--245\,s interval uses an independent 471040-network confirmation. For this interval, the MC estimate is $4.311\times10^{-6}\,\mathrm{s}^{-1}$, with a 95\% confidence interval of $[1.071,7.551]\times10^{-6}\,\mathrm{s}^{-1}$, containing the analytical value $4.395\times10^{-6}\,\mathrm{s}^{-1}$. The centered analytical finite differences also agree with the response formula.

Fig.~\ref{fig:real_trace_E2}(b) presents the signed coverage-rate decomposition under the adopted flux reconstruction. Transport and boundary contributions frequently oppose each other, while the infrastructure term captures the response of conditional BS activation. Under the proportional-source representation, the normalized source contribution vanishes. The individual transport and boundary contributions are reconstruction-dependent, whereas their combination with the remaining terms gives the analytical coverage rate.

The final conditional MC estimates are consistent with the analytical coverage responses across all 15 evaluated intervals, as indicated by their pointwise 95\% confidence intervals.

Table~\ref{tab:real_trace_summary} summarizes the numerical validation results by session. Experiment E1 coverage-difference and association checks use separate 512-network and 7744-network evaluations, respectively, while Experiment E2 includes 14 original 5000-network estimates and one independent 471040-network confirmation.

\begin{table}[t]
	\centering
	\caption{Real-trace numerical validation against analytical predictions.}
	\label{tab:real_trace_summary} 
	\vspace*{-3mm}
	\scriptsize
	\setlength{\tabcolsep}{5pt}
	\renewcommand{\arraystretch}{1.12}
	\begin{tabular}{@{}lccc@{}}
		\toprule
		& \multicolumn{2}{c}{Experiment E1} & Experiment E2 \\
		\cmidrule(lr){2-3}\cmidrule(l){4-4}
		Date & \makecell{Coverage\\difference} & Association & \makecell{Response\\inclusion} \\
		\midrule
		Oct. 29 & 5/5 & 20/20 & 5/5 \\
		Oct. 30 & 5/5 & 20/20 & 5/5 \\
		Nov. 1 & 5/5 & 20/20 & 5/5 \\
		\midrule
		Total & 15/15 & 60/60 & 15/15 \\
		\bottomrule
	\end{tabular}
	\vspace*{-4mm}
\end{table}


\section{Conclusion}\label{sec:conclusion} 

This paper has developed a field--measure framework for analyzing wireless performance under nonstationary spatial demand. For demand-conditioned Poisson infrastructure, we have derived spatial association and SINR coverage expressions, and have established a coverage-evolution identity driven by population-balance dynamics. The associated nonlocal response kernel characterizes the competing serving and interference effects of infrastructure activation.

Beyond instantaneous coverage evaluation, we have established a marginal-value criterion and a finite-change bound for budget-preserving spatial activation, together with necessary first-order conditions for locally optimal configurations. We have also derived an exact finite field--measure interaction identity and its response-kernel representation, linking demand redistribution to infrastructure-induced changes in local coverage. These results characterize the dependence of network performance on the spatial organization of demand and infrastructure under the specified wireless model.

Matched finite-domain event-level tests support the spatial coverage integrals across 40 coverage cases, and pNEUMA-driven association checks agree with finite-domain analytical predictions across 60 pointwise comparisons. Analytical FDs corroborate the derived temporal response, while independent MC rate estimates retain the stated precision limits. The resulting framework links evolving demand to conditional network geometry and provides marginal-value tests for spatial activation under nonstationary demand.



\appendices

\section{Proof of Proposition~\ref{prop:inhom_coverage}}\label{app:proof_inhom_coverage} 

Fix the demand field and a receiver at $\bm x$. Consider a candidate tier-$k$ serving BS at $\bm y$ with distance $r=\|\bm x-\bm y\|$. Under biased average-power association, it is selected if every other tier-$j$ point lies outside $B(\bm x,C_{j,k}r)$. The reduced Palm distribution of a Poisson process agrees with its original distribution, and hence the exclusion probability is
\begin{equation} 
	\exp\!\left(-\sum_{j=1}^K\int_{B(\bm x,C_{j,k}r)}
	\lambda_{\mathrm a,j}(\bm z,t)\,\mathrm d\bm z\right).
	\label{eq:proof_void}
\end{equation}
The Campbell--Mecke formula applied to the candidate point yields \eqref{eq:inhom_association}. The serving point itself is excluded from the residual tier-$k$ process under the reduced Palm distribution.

For coverage, let $s=\gamma_kr^\alpha/P_k$. The exponential serving-link fading gives a factor $\exp ({-s\sigma^2})$. Conditional on the serving candidate, all potential interferers inside the association exclusion disks are absent. For the tier-$j$ points outside the disk, the Poisson probability generating functional gives
\begin{equation} 
		\exp\!\Bigg(\! -\! \int_{\|\bm z-\bm x\|\ge C_{j,k}r}\!\!
		\lambda_{\mathrm a,j}(\bm z,t)
		\, \frac{sP_j\|\bm z-\bm x\|^{-\alpha}}
		{1\! +\! sP_j\|\bm z\! -\! \bm x\|^{-\alpha}}
		\,\mathrm d\bm z\Bigg).
	\label{eq:proof_PGFL}
\end{equation}
Multiplying the exclusion probabilities, interference factors, and noise term over tiers gives $F_k$ in \eqref{eq:inhom_F}. Summing the Campbell--Mecke integrals for all mutually exclusive serving candidates yields \eqref{eq:inhom_q}. Averaging over the demand distribution gives \eqref{eq:inhom_P}.

\section{Homogeneous Poisson Specialization}\label{app:performance_derivation} 

For comparison with a homogeneous network, suppose that each tier has a spatially constant active intensity $\lambda_{\mathrm a,k}(t)>0$. This specialization is a separate activation schedule and does not follow from a spatially varying local sigmoid rule. The demand field may remain nonuniform, but the homogeneous network's local association and coverage probabilities are translation invariant. In this appendix we set $\sigma^2=0$ and retain the common $\alpha>2$.

For a candidate tier-$k$ serving station at distance $r$, the probability of having no stronger biased-power station from any tier is $\exp(-\pi r^2\Lambda_{k,\mathrm{assoc}}(t))$, where
\begin{equation} 
	\Lambda_{k,\mathrm{assoc}}(t)=\sum\nolimits_{j=1}^K
	\lambda_{\mathrm a,j}(t)C_{j,k}^2.
	\label{eq:homogeneous_assoc_intensity}
\end{equation}
Consequently, the tier association probability is
\begin{align} 
		A_k(t)&=2\pi\lambda_{\mathrm a,k}(t)
		\int_0^\infty r\,e^{-\pi r^2\Lambda_{k,\mathrm{assoc}}(t)}
		\,\mathrm dr \nonumber \\
		&=\frac{\lambda_{\mathrm a,k}(t)}{\Lambda_{k,\mathrm{assoc}}(t)}
		=\frac{\lambda_{\mathrm a,k}(t)(P_k\mathcal W_k)^{2/\alpha}}
		{\sum_{j=1}^K\lambda_{\mathrm a,j}(t)
			(P_j\mathcal W_j)^{2/\alpha}}.
	\label{eq:app_assoc_final}
\end{align}
Conditional on association with tier $k$, the serving distance $R_k$ has density
\begin{equation} 
	f_{R_k\mid k}(r)=2\pi\Lambda_{k,\mathrm{assoc}}(t)r
	e^{-\pi r^2\Lambda_{k,\mathrm{assoc}}(t)},\quad r>0.
	\label{eq:serving_dist_pdf}
\end{equation}

Given $R_k=r$, the interfering tier-$j$ BSs lie outside the disk of radius $C_{j,k}r$. For $s=\gamma_kr^\alpha/P_k$, the conditional Laplace transform of their interference is
\begin{equation} 
		\mathcal L_{I_j\mid r,k}(s)
		=\exp\!\Bigg(\! -2\pi\lambda_{\mathrm a,j}(t)
		\! \int_{C_{j,k}r}^\infty\! 
		\frac{sP_ju^{-\alpha}}
		{1\! +\! sP_ju^{-\alpha}}\,u\,\mathrm du\Bigg)\! .\!
\end{equation}
Substituting $u=C_{j,k}r\sqrt{v}$ gives
\begin{equation} 
	\mathcal L_{I_j\mid r,k}(s)
	=\exp \left({-\pi r^2\lambda_{\mathrm a,j}(t)\rho_{j,k}}\right),
	\label{eq:laplace_final}
\end{equation}
where
\begin{equation} 
		\rho_{j,k}=C_{j,k}^{2}\int_1^\infty
		\frac{\theta_{j,k}}{v^{\alpha/2}+\theta_{j,k}}
		\,\mathrm dv, \quad
		\theta_{j,k}=\frac{\gamma_k\mathcal W_k}{\mathcal W_j}.
	\label{eq:homogeneous_rho}
\end{equation}
The serving-link Rayleigh fading and the conditional independence of the tier processes yield
\begin{align} 
		P_{\mathrm c}^{(k)}(t)
		&=\int_0^\infty f_{R_k\mid k}(r)
		\prod\nolimits_{j=1}^K\mathcal L_{I_j\mid r,k}(s)
		\,\mathrm dr \nonumber \\
		&=\frac{\Lambda_{k,\mathrm{assoc}}(t)}
		{\Lambda_{k,\mathrm{assoc}}(t)
			+\sum_{j=1}^K\lambda_{\mathrm a,j}(t)\rho_{j,k}}.
	\label{eq:app_cov_final}
\end{align}
The total demand-weighted coverage is $P_{\mathrm{cov}}(t)=\sum_kA_k(t)P_{\mathrm c}^{(k)}(t)$, since local performance is independent of receiver position in this specialization.

\section{Proof of Theorem~\ref{thm:coverage_evolution}}\label{app:proof_cov_evolution} 

Differentiating the normalized coverage functional gives
\begin{equation} 
		\frac{\mathrm dP_{\mathrm{cov}}}{\mathrm dt}
		={}\frac{1}{N}\int_{\mathbb R^2}
		\bigl(q\,\partial_t\lambda+\lambda\,\partial_tq\bigr)
		\,\mathrm d\bm x
		-\frac{P_{\mathrm{cov}}}{N}\frac{\mathrm dN}{\mathrm dt}.
	\label{eq:proof_Pdot}
\end{equation}
Integrating \eqref{eq:demand_balance} over $B_R$ and taking $R\to\infty$ using the first boundary condition yields $\mathrm dN/\mathrm dt=\int_{\mathbb R^2}S\,\mathrm d\bm x$. The second boundary condition and integration by parts give
\begin{equation} 
	-\int_{\mathbb R^2}q\,\nabla\cdot\bm J\,\mathrm d\bm x
	=\int_{\mathbb R^2}\bm J\cdot\nabla q\,\mathrm d\bm x.
\end{equation}
Substituting $\partial_t\lambda=S-\nabla\cdot\bm J$ into \eqref{eq:proof_Pdot} establishes \eqref{eq:cov_balance}.

For the local response, differentiation of \eqref{eq:inhom_F}, with $r=\|\bm x-\bm y\|$ fixed inside the derivative, gives
\begin{align} 
		\partial_tF_k(\bm x,\bm y,t)
		=& -F_k(\bm x,\bm y,t) \sum_{j=1}^K
		\int_{\mathbb R^2}
		\chi_{j,k}\bigl(r,\|\bm x-\bm z\|\bigr) \nonumber \\
		& \qquad \times \partial_t\lambda_{\mathrm a,j}(\bm z,t)
		\,\mathrm d\bm z.
	\label{eq:proof_Fdot}
\end{align}
Applying the product rule to \eqref{eq:inhom_q} and interchanging $\bm y$ and $\bm z$ integrations gives
\begin{align} 
		\partial_tq(\bm x,t)
		=&\sum_{j=1}^K\int_{\mathbb R^2}
		F_j(\bm x,\bm z,t)
		\partial_t\lambda_{\mathrm a,j}(\bm z,t)
		\,\mathrm d\bm z \nonumber \\
		&\hspace*{-5mm}-\sum_{j,k=1}^K\int_{\mathbb R^2}
		\partial_t\lambda_{\mathrm a,j}(\bm z,t)
		\biggl(\int_{\mathbb R^2}
		\lambda_{\mathrm a,k}(\bm y,t)\nonumber \\
		&\hspace*{-5mm}\times F_k(\bm x,\bm y,t)
		\chi_{j,k}\bigl(\|\bm x \!-\! \bm y\|,
		\|\bm x \!-\! \bm z\|\bigr)
		\,\mathrm d\bm y\biggr) \mathrm d\bm z.\!
\end{align}
Collecting the terms multiplying $\partial_t\lambda_{\mathrm a,j}$ yields \eqref{eq:cov_local_response} and \eqref{eq:cov_response_kernel}. For a sigmoid-activated tier, differentiation with fixed $\beta$ and $\lambda_{\mathrm{th}}$ gives $\partial_tp_{\mathrm a,j}=\beta p_{\mathrm a,j}(1-p_{\mathrm a,j})\partial_t\lambda$. Combining this with \eqref{eq:demand_balance} proves \eqref{eq:activation_rate}.

\section{First Variation of Demand-Weighted Performance}\label{app:first_variation} 

At a fixed time, consider a bounded, compactly supported perturbation $h$ for which $\lambda+\varepsilon h\geq0$ almost everywhere on a nontrivial one-sided or two-sided interval of $\varepsilon$ containing zero. The baseline tier intensities and propagation parameters remain fixed. Derivatives at the boundary of the admissible set are understood along feasible directions. The response kernel in \eqref{eq:cov_response_kernel} is the functional derivative of local coverage with respect to each active intensity. For $j\in\mathcal D$, the activation rule gives $\delta\lambda_{\mathrm a,j}=\lambda_jg'_j(\lambda)h$, and permanently active tiers have zero variation. Substituting in \eqref{eq:cov_local_response}, with the time derivative replaced by the perturbation derivative, yields \eqref{eq:demand_to_local_sensitivity}.

Differentiating $\mathcal P[\lambda]=N^{-1}\int\lambda\,\mathcal Q[\lambda]$ also gives $\delta N=\int h$. The product and quotient rules yield
\begin{equation*}
	D\mathcal P[\lambda]h=\frac{1}{N}\int_{\mathbb R^2}
	\left((q-P_{\mathrm{cov}})h+\lambda D\mathcal Q[\lambda]h\right)\mathrm d\bm x.
\end{equation*}
Fubini's theorem then gives \eqref{eq:demand_weighted_first_variation} under the stated integrability assumptions.

\section{Proof of Proposition~\ref{prop:budget_activation} and Corollary~\ref{cor:budget_stationarity}}
\label{app:proof_budget_activation} 

Fix a receiver at $\bm x$ and let $F_{k,s}$ denote the candidate-coverage factor in \eqref{eq:inhom_F} evaluated at $\bm a+s\bm\eta$. Define
\begin{equation} 
	U_k(\bm y)=\int_{\Omega_{\mathrm c}}\eta_j(\bm z)\chi_{j,k}\bigl(\|\bm x-\bm y\|,\|\bm x-\bm z\|\bigr)\,\mathrm d\bm z.
\end{equation}
Since $0\leq\chi_{j,k}\leq1$, $|U_k(\bm y)|\leq\|\eta_j\|_1$. Moreover, $\partial_sF_{k,s}=-F_{k,s}U_k$. Differentiating the coverage expression in \eqref{eq:inhom_q} and interchanging the integrals gives
\begin{equation} 
	\frac{\mathrm d}{\mathrm ds}\mathcal P(p,\bm a+s\bm\eta)\bigg|_{s=0}
	=\int_{\Omega_{\mathrm c}}V_j[\bm a](\bm z)\eta_j(\bm z)\,\mathrm d\bm z.
\end{equation}
This establishes the first-order term in \eqref{eq:activation_first_variation}.

Differentiating a second time yields
\begin{align} 
		\partial_s^2q_{\bm a+s\bm\eta}(\bm x)
		=&-2\int_{\Omega_{\mathrm c}}\eta_j(\bm y)F_{j,s}(\bm x,\bm y)U_j(\bm y)\,\mathrm d\bm y \nonumber \\
		&\hspace*{-10mm}+\! \sum_{k=1}^K\! \int_{\mathbb R^2}\! (a_k\! +\! s\eta_k)(\bm y)F_{k,s}(\bm x,\bm y)U_k(\bm y)^2\,\mathrm d\bm y.
\end{align}
Here $\eta_k=0$ for $k\neq j$. Since $0\leq F_{k,s}\leq1$ and $\sum_k\int(a_k+s\eta_k)F_{k,s}=q_{\bm a+s\bm\eta}\leq1$, we obtain $|\partial_s^2q_{\bm a+s\bm\eta}(\bm x)|\leq3\|\eta_j\|_1^2$. Averaging over $p$ and applying Taylor's formula with integral remainder proves \eqref{eq:activation_finite_remainder}. For the transfer in \eqref{eq:budget_transfer}, $\|\eta_j\|_1=2\delta$ and the first-order term equals $\delta\big(\overline V_j(A)-\overline V_j(B)\big)$, giving \eqref{eq:budget_gain_bound}.
This completes the proof of Proposition~\ref{prop:budget_activation}.

For Corollary~\ref{cor:budget_stationarity}, let $a_j$ be any feasible intensity and consider the segment $a_j^*+s(a_j-a_j^*)$, $s\in[0,1]$. Since $a_j^*$ is a local maximizer, the right derivative at $s=0$ is nonpositive:
\begin{equation*}
	\int_{\Omega_{\mathrm c}}V_j[\bm a^*](\bm z)
	\big(a_j(\bm z)-a_j^*(\bm z)\big)\,\mathrm d\bm z\leq0.
\end{equation*}
Hence $a_j^*$ maximizes the linear functional induced by $V_j[\bm a^*]$ over the feasible set. Since $\Omega_{\mathrm c}$ is nonatomic and the admissible intensities satisfy box and integral constraints, the standard exchange argument yields a threshold $\nu_j$ satisfying \eqref{eq:budget_stationarity} almost everywhere. This completes the proof of Corollary~\ref{cor:budget_stationarity}.

\section{Proof of Proposition~\ref{prop:finite_interaction}}\label{app:proof_finite_interaction} 

By the definition of $P_{uv}$, direct expansion gives $\Delta_{\mathrm{int}}P=\int_{\mathbb R^2}(p_1-p_0)(q_{\bm a_1}-q_{\bm a_0})\,\mathrm d\bm x$, proving \eqref{eq:interaction_exact}. Under the additional integrability assumptions, the fundamental theorem of calculus along $\bm a_s$ and the response kernel in \eqref{eq:cov_response_kernel} give
\begin{equation} 
	\Delta q(\bm x)=\sum_{j=1}^K\int_0^1\int_{\mathbb R^2}\mathcal G_j[\bm a_s](\bm x,\bm z)\Delta a_j(\bm z)\,\mathrm d\bm z\,\mathrm ds.
\end{equation}
Substituting this expression into \eqref{eq:interaction_exact} and applying Fubini's theorem establishes \eqref{eq:interaction_kernel_path}.

Since $p_0$ and $p_1$ are probability densities, $\int_{\mathbb R^2}\Delta p\,\mathrm d\bm x=0$. Therefore, subtracting any constant from $\Delta q$ leaves the interaction unchanged. Choosing the midpoint of its essential range gives $|\Delta_{\mathrm{int}}P|\leq\frac12\|\Delta p\|_1\operatorname{osc}(\Delta q)$. The pointwise bound $|\mathcal G_j[\bm a_s](\bm x,\bm z)|\leq1$ follows directly from \eqref{eq:cov_response_kernel} and $0\leq q_{\bm a_s}(\bm x)\leq1$. Applying this bound to the path representation gives $|\Delta q(\bm x)|\leq\sum_j\|\Delta a_j\|_{L^1(\mathbb R^2)}$, and therefore $\operatorname{osc}(\Delta q)\leq2\sum_j\|\Delta a_j\|_{L^1(\mathbb R^2)}$.  Combining these inequalities proves \eqref{eq:interaction_bound}.

\end{document}